\documentclass[11pt]{article}

\usepackage[margin=1in]{geometry}
\usepackage{amsmath,amssymb,amsthm,bm}
\usepackage{newtxtext,newtxmath}
\usepackage{booktabs}
\usepackage{float}
\usepackage[page]{appendix}
\usepackage{slashed}
\usepackage{graphicx}
\usepackage{subcaption}
\usepackage{cite}
\usepackage{authblk}

\usepackage[dvipsnames]{xcolor}
\usepackage[
    colorlinks=true,
    linkcolor=NavyBlue,
    urlcolor=NavyBlue,
    citecolor=NavyBlue
]{hyperref}

\numberwithin{equation}{section}

\newcommand{\C}{\mathcal{C}}
\newcommand{\eps}{\epsilon}
\newcommand{\mI}{\mathcal{I}}
\newcommand{\bh}{\boldsymbol{h}}
\newcommand{\bn}{\boldsymbol{n}}

\newcommand{\arctanh}{\text{arctanh}}

\title{\textbf{Giant three-point functions from supersymmetric D3-branes}}

\author[1]{Prokopii Anempodistov\thanks{anempodistov.pa@gmail.com}}
\author[1,2,3]{Adolfo Holguin\thanks{adolfo.holguin@phys.ens.psl.eu}}
\author[1]{Vladimir Kazakov}

\affil[1]{\textit{
    Laboratoire de Physique de l'École Normale Supérieure\\
    CNRS, Université PSL, Sorbonne Université,
    24 rue Lhomond, 75005 Paris, France
}}
\affil[2]{\textit{
   Institut Philippe Meyer,  \'Ecole Normale Sup\'erieure \\
24 rue Lhomond, F-75005, Paris, France
}}
\affil[3]{\textit{School of Mathematics \& Hamilton Mathematics Institute, Trinity College Dublin, 17 Westland Row, Dublin 2, Ireland}}
\date{}

\begin{document}

\maketitle

\begin{abstract}
We propose a holographic description of non-extremal three-point functions of the heavy half-BPS operators in $\mathcal{N}=4$ Supersymmetric Yang-Mills theory. We focus on giant graviton operators whose conformal dimensions are of order $N$. On the supergravity side we construct supersymmetric D3-brane embeddings in $AdS_5 \times S^5$ which smoothly interpolate between giant graviton states near the insertion points on the AdS boundary.
Evaluating the on-shell D3-brane action for these configurations we find precise agreement with the gauge theory results both for sphere and AdS giant gravitons at leading order in the large-$N$ limit. Depending on the external charges, for sphere giants we find two regimes with one real or two complex conjugate saddles, and we comment on the transition between the two.

\end{abstract}

\medskip

\noindent

\bigskip

\setcounter{tocdepth}{2}
\newpage
\tableofcontents

\newpage
\section{Introduction}

The large-$N$ limit of gauge theories provides a useful approximation scheme to otherwise strongly coupled system. This idea is particularly successful in the \textit{planar} `t Hooft limit of superconformal field theories which via the AdS/CFT correspondence related the problem to weakly coupled string dynamics in asymptotically anti-de Sitter spacetimes \cite{Maldacena:1997re,Gubser:1998bc,Witten:1998qj}. In this regime correlation functions of single trace operators admit a topological expansion in the genus of the corresponding Feynman graphs, with the leading contributions coming from planar graphs \cite{tHooft:1973alw}. For such "small" operators, with dimensions $\Delta\sim N^0$, efficient integrability approaches has been developed for determining the spectrum of conformal dimensions~\cite{Beisert:2010kp,Gromov:2013pga,Gromov:2014caa} and even for structure constants~\cite{Basso:2015zoa,Escobedo:2010xs,Kostov:2012jr,Basso:2015eqa,Eden:2015ija,Basso:2017muf,Basso:2019diw,Basso:2022nny,Bercini:2022jxo,Basso:2025mca,Ekhammar:2026sli,Bargheer:2026kon} in theories such as $\mathcal{N}=4$ SYM, allowing for tests of the AdS/CFT correspondence at finite coupling. However it has been understood since early investigations on the subject that the planar expansion breaks down in the regime where correlation functions involve a large (of order $N$) numbers of fields, such as processes involving baryonic operators \cite{Witten:1979kh}. The origin of the breakdown of the planar approximation can be identified with non-perturbative effects arising from states whose mass scales with $N$. Since the AdS/CFT correspondence is believed to hold non-perturbatively it is of great interest to develop techniques for studying the large $N$ limit of such processes; for some recent developments see \cite{Jiang:2019xdz, Chen:2019gsb, Berenstein:2022srd,  deMelloKoch:2024sdf,Kazakov:2024ald, Anempodistov:2025maj}. 

Generically the expectation is that states in SYM theories whose mass or conformal dimension is of order $N$ have a dual description in terms of \textit{giant graviton} D-branes \cite{McGreevy:2000cw}; in $AdS_5\times S^5$ these are D3-branes wrapping compact cycles supported by background flux \cite{Hashimoto:2000zp,Grisaru:2000zn}. This feature makes baryonic operators sharp probes of any putative geometric dual to a large $N$ gauge theory. One important conceptual question is whether one can read off the shape of the holographic dual of a given correlation function.  By now there is a vast amount of checks of this proposal particularly in the context of heavy-heavy-light correlation functions of half-BPS operators in $\mathcal{N}=4$ super Yang-Mills~\cite{Corley:2001zk,Balasubramanian:2001nh,Berenstein:2003ah, Bissi:2011dc, Caputa:2012yj, Lin:2012ey, Yang:2021kot,Holguin:2022zii}. Much less is known for multi-point correlation functions of giant gravitons and for operators which preserve less supersymmetry\footnote{For some early work on multi-giant extremal correlators in the plane wave limit see \cite{Sheikh-Jabbari:2005skb, Kovacs:2015xha, Hirano:2018xmh}.}. Another motivation for studying multi-point correlation functions of giant operators is to develop the holographic dictionary for semiclassical states. Early works aimed to construct classical string worldsheet configurations corresponding to multi-point correlators of long single trace operators, but establishing a precise dictionary has turned out to be a daunting task. The simplest case of three-point correlators of half-BPS single trace operators in the semiclassical regime featured as a starting point to a series of works aiming to computing structure constants of non-protected operators at strong coupling \cite{Tseytlin:2003ac, Zarembo:2010rr,Janik:2010gc, Klose:2011rm, Minahan:2012fh}. Said program was met with various conceptual challenges, such as the necessity of precise forms for vertex operators which have only been addressed quite recently in the case of half-BPS operators \cite{Berkovits:2019rwq, Fleury:2026xpg, Alday:2026xfe}. 

\begin{figure}[H]
    \centering
    \includegraphics[width=0.8\linewidth]{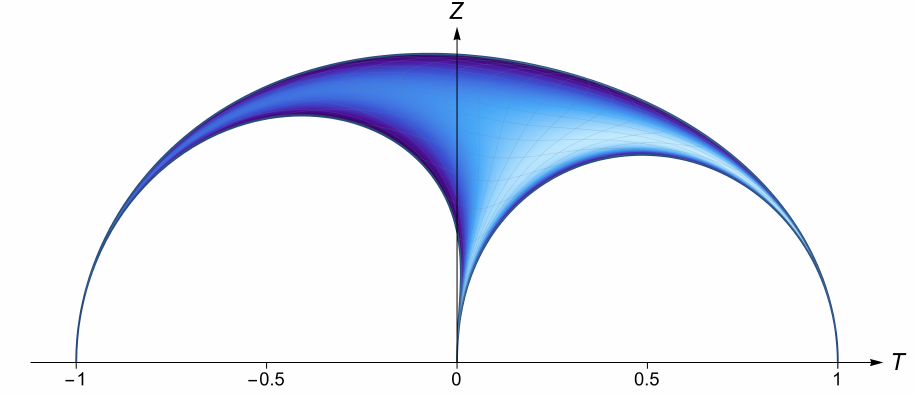}
    \caption{The $AdS_2$ part of the D3-brane embedding in the Poincar\'e plane, relevant for the calculation of the non-extremal three-point function of sphere giant gravitons. The coloring corresponds to the size of a wrapped $S^2$ in the transverse space.}
    \label{fig:nonequal_charges}
\label{fig:3-punctures}\end{figure}

The goal of this paper is to determine the holographic description of three-point correlators of half-BPS giant graviton operators. This is an attractive set up because non-renormalization theorems give full control of the correlators on both sides of the duality, and as we will see their large-$N$ limits are rich enough to display non-trivial phenomena as we change the charges of the external operators. Unlike the case of heavy string operators, issues of wavefunction factors are unimportant for obtaining giant correlators at leading order in the large-$N$ limit, allowing us to obtain precise matches between the gauge theory correlators and their holographic duals.  At a technical level we construct a new class of complex saddle points to the action of D3-brane in $AdS_5\times S^5$ with three asymptotic legs approaching the boundary of $AdS_5$ by solving the kappa-symmetry constraints from the residual supersymmetry of the three point function. The topology of these solutions is that of a three-punctured sphere times a sphere which sits inside either $AdS_5$ or $S^5$. The solutions are built from holomorphic maps 
\begin{equation}
    \Gamma_+(z): \mathbb{CP}^{1}\setminus\{0,1,\infty\} \rightarrow SL(2,\mathbb{C})/\mathbb{C}^*,
\end{equation}
which approach the conformal boundary of $SL(2,\mathbb{C})/\mathbb{C}^*$ at three points, see Fig.\ref{fig:3-punctures} for the shape of this D3-brane in the Poincar\'e plane. Although our construction is inspired by the work on giant gravitons in twisted holography \cite{Budzik:2022hcd}, our holomorphic curves play a slightly different role to the curves wrapped by topological B-branes and in particular they must satisfy additional positivity constraints for them to lift to solutions in $AdS_5\times S^5$ with the correct charges. 

This paper is organized as follows.  In Section~\ref{sec:matrix-results} we give the large-$N$ behaviour of the normalized OPE coefficient of three Schur polynomial operators all in fully symmetric or anti-symmetric representations of $U(N)$.  We also review the kinematics of three point functions of half-BPS operators focusing on the residual supersymmetry algebra of those correlators. In Section~\ref{sec:BPS-equations} we use the supersymmetries of the three-point function to determine a set of coordinates for (euclidean) $AdS_5\times S^5$ which manifest the residual symmetries and use these to obtain the form of the Killing spinors associated to the three point function supersymmetry algebra. We determine the BPS equations for a probe D3-brane and re-express them as a set of holomorphic conditions on the embedding functions, and in Section~\ref{sec:particular-solutions} we solve said conditions for the cases of sphere giant graviton two- and three-point functions. In Section~\ref{sec:On-shell-action} we compute the action of the three-point function solutions and demonstrate an exact match with the large $N$ asymptotics of the exact field theory correlator. In Section~\ref{sec:comments-on-solutions} we comment on some features of the solution, comparing them to the known string results and extremal limits. Finally, the Section~\ref{sec:Conclusions} is devoted to conclusions and possible future directions. The Appendices contain the technical details, as well as the case of the AdS giant graviton three-point functions, where we also find precise agreement with the gauge theory prediction in the large-$N$ limit.

\section{ Structure Constants of Giant Gravitons  from \(\mathcal{N}=4 \) SYM}
\label{sec:matrix-results}

In this section we summarize the large-$N$ predictions for the protected
three-point structure constants of half-BPS giant graviton operators. We consider the cases with all three operators in either symmetric ($\mathrm S$) or
antisymmetric ($\mathrm A$) representations of $U(N)$. The exact finite-$N$
correlators were obtained in~\cite{Abajian:2023jye} via the matrix model reduction of protected $\mathcal{N}=4$ SYM correlators. We state the exact result for the
structure constant and its leading asymptotics in the large \(N\) limit for the charges of symmetric or antisymmetric representations scaling as \(N\); the detailed derivation of these actions and the subleading prefactors from the exact formula is deferred to the Appendix~\ref{app:C123}.

\subsection{Exact structure constants and their large $N$ limits}

The giant graviton operators $O_{J}(x,y)$ carrying the charge $J$ of $R$-symmetry  are the one-row (symmetric) or one-column (antisymmetric) $GL(N)$ characters of the scalar field
$\Phi(x,y)=y^I\Phi_I(x)$, with polarization $y$, such that $y\cdot y=0$. Their two- and
three-point functions are protected \cite{Lee:1998bxa, Baggio:2012rr}. Introducing the bridge variables
\begin{equation} \label{def-bridge}
 b_1=\frac{j_2+j_3-j_1}{2},\qquad
 b_2=\frac{j_1+j_3-j_2}{2},\qquad
 b_3=\frac{j_1+j_2-j_3}{2},
 \qquad j_a=\frac{J_a}{N},
\end{equation}    
and writing the free propagators as 
$d_{ab}=(y_a\cdot y_b)/(x_a-x_b)^2$, their kinematic dependence is given by
\begin{align}
 \langle O_{J_1}(x_1,y_1)O_{J_2}(x_2,y_2)\rangle
 &=\delta_{J_1,J_2}\,d_{12}^{J_1}\,Z_2(J_1),\\
 \langle O_{J_1}(x_1,y_1)O_{J_2}(x_2,y_2)O_{J_3}(x_3,y_3)\rangle
 &=d_{23}^{Nb_1}d_{13}^{Nb_2}d_{12}^{Nb_3}
  \, Z_3(J_1,J_2,J_3).
\end{align}
After stripping off the trivial conformal and R-symmetry dependence, the structure constant is
\begin{equation}
 C_N^{\mathrm{S,A}}(\boldsymbol j)
 =\frac{Z^{\mathrm{S,A}}_3(J_1,J_2,J_3)}
 {\sqrt{\prod_{a=1}^3 Z^{\mathrm{S,A}}_2(J_a)}}.
\end{equation}
Unless otherwise stated, sums and products
over an operator index run over $a=1,2,3$.
The charges obey the triangle inequalities $b_j\ge 0$ and
$J_1+J_2+J_3\in2\mathbb Z$. 
Put $s=b_1+b_2+b_3=(j_1+j_2+j_3)/2$. In this notation the exact
anti-symmetric result~\cite{Abajian:2023jye} is
\begin{equation}  \label{eq:matrix-exact}
\begin{aligned}
 C_N^{\mathrm A}(\boldsymbol j)
 &=(-1)^{N s}\frac{(-N)_{Ns}} {\sqrt{\prod_{a=1}^3\left(N-N j_a+1\right)_{Nj_a}}}\,
 {}_3F_2\!\left(
 \begin{matrix}-Nb_1,-Nb_2,-Nb_3\\1,1+N(1-s)\end{matrix};1\right)
\\
 &=(-1)^{N(1-s)} \sqrt{N+1}\,\begin{pmatrix}
    \frac{N(b_2+b_3)}{2}& \frac{N(1-b_2)}{2}& \frac{N(1-b_3)}{2}\\\frac{N(b_3-b_2)}{2}& \frac{N(2b_1+b_2-1)}{2}& \frac{N(1-2b_1-b_3)}{2}
 \end{pmatrix},
\end{aligned}
\end{equation}
where the last expression is in terms of Wigner $3j$ symbols. 
For symmetric representations the formal continuation is
\begin{equation}
  C_N^{\mathrm S}(\boldsymbol j)=C_{-N}^{\mathrm A}(-\boldsymbol j).  
\end{equation}

We now take $N\to\infty$ at fixed $j_a=O(1)$.
The asymptotics of
the terminating hypergeometric series in~\eqref{eq:matrix-exact}
are obtained by scaling its summation index with $N$ and applying
the saddle-point approximation, together with Stirling's expansion
of the Pochhammer factors. The contributing saddles determine the
leading actions, while Gaussian fluctuations around nondegenerate
saddles give the pre-exponential factors.

We consider the non-extremal cases $b_a>0$, with $j_a>0$ in the
symmetric case and $0<j_a<1$ in the antisymmetric case, where the corresponding structure constants are non-zero.
The asymptotics are particularly simply in the variables:
\begin{align}
\ell_a&=\frac{b_ab_b+b_ab_c-b_bb_c}{2\sqrt{ b_1b_2b_3}},
 \qquad \{a,b,c\}=\{1,2,3\} \\ \ell_0&=\ell_1+\ell_2+\ell_3.
\end{align}
for which
\begin{equation}\label{eq:matrix-ell}
 j_a=\ell_0^2-\ell_a^2.
\end{equation}

Below in this section we display the leading saddle contributions to the structure constants, leaving their  derivation together with the explicit pre-exponential factors to the 
appendix~\ref{app:C123}. The main goal of this paper is to reproduce these exponential asymptotics from the  dual IIB supergravity  approach.

\subsubsection{Symmetric representations}

The symmetric structure constant has a single saddle point and  its large \(N\) asymptotics take the form
\begin{equation}
 \begin{aligned}
\frac{1}{N}\log C_N^{\mathrm{S}}(\boldsymbol j) \simeq \sum_{a=1}^3(1+j_a)
       \arctanh\left(\frac{\ell_a}{\sqrt{1+\ell_0^2}}\right)
       -\arctanh\left(\frac{\ell_0}{\sqrt{1+\ell_0^2}}\right).
 \end{aligned}
 \label{eq:matrix-symmetric}
\end{equation}
The arguments of $\arctanh$ lie in $(-1,1)$, so the
action is manifestly real.

\subsubsection{Antisymmetric representations}
\label{sec: antisym}

For the antisymmetric representations there are two different regimes separated by $\ell_0=1$. In the regime $\ell_0<1$ there are two complex conjugate saddles with purely imaginary action leading to the oscillatory behavior, while for $\ell_0>1$ the relevant saddle has exponentially decaying behavior, like in the symmetric case. For example, for equal charges $j_1=j_2=j_3=j$, one has
$b_1=b_2=b_3=j/2$ and $\ell_0^2=9j/8$. The boundary is therefore
$j=8/9$: the structure constant is oscillatory for $0<j<8/9$
and exponentially suppressed for $8/9<j<1$. At $j=8/9$, the two
saddles coalesce.

\paragraph{Oscillatory regime: $\ell_0<1$.}
For $k=\sqrt{1-\ell_0^2}>0$, the action is purely imaginary and there are two saddles with action:
\begin{equation}
 \mathcal S^{\pm}_{\mathrm A}(\boldsymbol{\ell})
 =\pm i\left[\sum_{a=1}^3(1-j_a)\arctan\left(\frac{\ell_a}{\sqrt{1-\ell_0^2}}\right)
             -\arctan\left(\frac{\ell_0}{\sqrt{1-\ell_0^2}}\right)\right].
 \label{eq:matrix-antisymmetric-action}
\end{equation}
Two conjugate saddles contribute. Their leading interference has the form 
\begin{equation}
C_N^{\mathrm{A}}(\boldsymbol j)\sim e^{N \mathcal S^{+}_{\mathrm A}(\boldsymbol{\ell})}+ e^{N \mathcal S^{-}_{\mathrm A}(\boldsymbol{\ell})}.
 \label{eq:matrix-interference}
\end{equation}

\paragraph{Exponentially suppressed regime: $\ell_0>1$.}
The coefficient has an overall factor of $(-1)^{N-\frac{J_1+J_2+J_3}{2}}$.  The contributing saddle is the exponentially decaying analytic continuation of the oscillating saddles:

\begin{equation}\label{antisym-exp}
   -\frac{1}{N} \log |C_N^{\mathrm{A}}(\boldsymbol j)|\simeq \sum_{a=1}^3 (1-j_a) \arctanh \left(\frac{\sqrt{\ell_0^2-1}}{\ell_a}\right)- \arctanh\left(\frac{\sqrt{\ell_0^2-1}}{\ell_0}\right).
\end{equation}

In the rest of this paper, we will reproduce these matrix model based results from the classical solutions for the D3-brane in IIB supergravity.

\subsection{Residual Symmetry}\label{sec: kinematics}

We end this section by summarizing useful facts about three point functions of chiral primaries in $\mathcal{N}=4$ SYM, particularly their residual supersymmetry algebra, which we will use later to constrain the D3-brane embeddings relevant for the three-point functions. More details can be found in the lecture notes \cite{Komatsu:2017buu} or in appendices of \cite{Basso:2015zoa}.

A generic configuration of three half-BPS operators is invariant under a $PSU(2|2)_D$ subgroup of the superconformal group, which is the diagonal subgroup of the isometries of half-BPS two-point function, $PSU(2|2)\times PSU(2|2)\subset PSU(2,2|4)$ 
\footnote{A good introduction into the oscillator formulation of this super-algebra can be found in~\cite{Marboe:2017dmb}.}. These symmetries become manifest if their spacetime positions and $R$-symmetry polarizations are brought to a canonical form. For instance three scalar operators on the plane can be brought to a common line, and their $R$-symmetry polarizations can be chosen so that they are related by rotations along a fixed axis. The bosonic symmetries of the residual supersymmetries correspond to rotations of the transverse spheres to these configuration of operators which we will often refer to as $SO(3)_X\times SO(3)_Y$.
The fermionic generators preserved by the configuration satisfy the algebra
\begin{equation}
  \{\mathbb Q_{\alpha a},\mathbb S^{\beta b}\}
  =\delta_a{}^b\,\mathsf M_\alpha{}^\beta
  +\delta_\alpha{}^\beta\,\mathcal R_a{}^b,
\end{equation}
where $M_\alpha^\beta$ and $\mathcal{R}_a^b$ are the rotation generators of $SO(3)_X\times SO(3)_Y$ respectively. 

Within the full bosonic $SO(2,4)\times SO(6)$ symmetries there is a set of broken generators forming an $SO(2,1)\times SO(3)$ which commute with  $SO(3)_X\times SO(3)_Y$. It will be useful to think of these generators being associated with collective coordinates of a given three point configuration. These can be thought of as isometries of $H_2\times S^2$ inside $EAdS_5\times S^5$, and they may be used to move the position of the operator insertions and polarizations. However these broken symmetry generators turn out to not commute with the full residual supersymmetries and only the following diagonal combination of generators $\mathcal L_A=J_A+K_A$ commutes with every supersymmetry generator. These are the twisted translated generators introduced in \cite{Drukker:2009sf}:
\begin{equation}
  \mathcal L_0=D-\widehat J,
  \qquad
  \mathcal L_+=\mathcal P+i\mathcal R_-,
  \qquad
  \mathcal L_-=\mathcal K+i\mathcal R_+.
\end{equation}
In practice we will always use the complexification of the residual algebra $PSU(2|2)^{\mathbb{C}}_D= SL(2|2)$, in which case the twisted translated frame generators close into an $SO(3,\mathbb{C})\cong SL(2,\mathbb{C})$ algebra. It can be shown that this algebra is the centralizer of $SL(2|2)$ inside $SL(4|4)$ which means that a choice of twisted translation generators uniquely fixes the set of supersymmetries preserved by the three point function. This fact will be important for selecting the bulk supersymmetries that the corresponding holographic calculation should respect.

\section{Supersymmetric embeddings}\label{sec:BPS-equations}

\subsection{Symmetry adapted coordinates} \label{sec:symmetric-coordinates}
Now we turn to the supergravity description of the three point function presented in the previous section. In order to do so one should introduce coordinates for $AdS_5\times S^5$ which reflect the symmetries of the correlator. We will work in Euclidean signature although we will often need to allow for the coordinates to take complex values. If we begin by using the bosonic symmetries,
the metric and five-form field strength for $EAdS_5\times S^5$ in a manifestly  $SO(3)_X \times SO(3)_Y$ is:
\begin{equation} \label{metric-symmetry-adapted}
\begin{aligned} 
     ds^2&= du^2 + \cosh^2u\, ds^2_{H_2}+ \sinh^2u \,d\Omega_X^2 + dv^2+ \cos^2 v\, d \Omega_R^2 + \sin^2v\, d\Omega_Y^2.\\
     F_5 &= 4 (-i\text{vol}(EAdS_5)+\text{vol}(S_5)).
\end{aligned}
\end{equation}
In these coordinates the manifest symmetries are $\left[SO(2,1)\times SO(3)\right]_{\text{broken}}\times SO(3)_X \times SO(3)_Y$. As discussed in Sec. \ref{sec: kinematics}, only a choice of a diagonal $SO(3, \mathbb{C})\cong SL(2,\mathbb{C})$ subalgebra of $\left[SO(2,1, \mathbb{C})\times SO(3,\mathbb{C})\right]_{\text{broken}}$ commutes with the residual supersymmetries. Using embedding coordinates $\boldsymbol{h}=(\hat{h}_1, i\hat{h}_2,i\hat{h}_3)$ and $ \boldsymbol{n}=(\hat{n}_1, \hat{n}_2,\hat{n}_3)$ for $H_2\times S^2$, the residual algebra consist of generators that leave  $\boldsymbol{h}\cdot \boldsymbol{n}=\cos\psi$ invariant.

In these coordinates we can parametrize the $H_2\times S^2$ in terms of two reference vectors $\boldsymbol{h}_0, \boldsymbol{n}_0$ with fixed $\cos\psi= \boldsymbol{h}\cdot \boldsymbol{n}$ as $\boldsymbol{h}= g\cdot \boldsymbol{h}_0$ and $\boldsymbol{n}= g\cdot \boldsymbol{n}_0$. Without loss of generality we will fix the reference vectors to be of the form
\begin{equation}
    \boldsymbol{h}_0=(1,0,0), \qquad \boldsymbol{n}_0= (\cos \psi, \sin\psi, 0).
\end{equation}

The metric in the embedding coordinates for both factors is 
\begin{equation}
    \begin{aligned}
        ds_{H_2}^2&= -d\boldsymbol{h}\cdot d\boldsymbol{h}= -\boldsymbol{h}_0^T \,(dg^T g) \,(g^T dg) \boldsymbol{h}_0= -\tau_2^2-\tau_3^2,\\
        d\Omega_R^2&= d\boldsymbol{n}\cdot d\boldsymbol{n} = (d\boldsymbol{n}_0^T g^T+ \boldsymbol{n}_0^T dg)\cdot(gd\boldsymbol{n}_0+ dg \boldsymbol{n}_0)= (\sin \psi \tau_1 -\cos\psi \tau_2)^2+ (d\psi+ \tau_3)^2.
    \end{aligned}
\end{equation}
where we introduced Maurer-Cartan forms $\tau_i L_i= g^T dg$ and $L_i$ are the $SO(3,\mathbb{C})$ generators.

\subsection{Killing spinor and SUSY projections}

The coframe for the metric in these coordinates takes the form
\begin{equation}
\begin{aligned}
  \vartheta^u&=du, &\vartheta^{h_p}&=\cosh u\,\hat\vartheta^{h_p},
   &\vartheta^{X_p}&=\sinh u\,\hat\vartheta^{X_p},\\
  \vartheta^v&=dv, &\vartheta^{r_p}&=\cos v\,\hat\vartheta^{r_p},
   &\vartheta^{Y_p}&=\sin v\,\hat\vartheta^{Y_p},
\end{aligned}
  \qquad
  ds^2=\sum_A\bigl(\vartheta^A\bigr)^2 ,
  \label{eq:frame}
\end{equation}
where $\hat\vartheta^{h_p}$, are the orthonormal coframes on the unit $H_2$, and  $\hat\vartheta^{X_p}$,
$\hat\vartheta^{r_p}$, $\hat\vartheta^{Y_p}$ are the coframes for the unit spheres. 
In the symmetric coordinates the coframe for the $H_2$ and $S^2$ factors are
\begin{equation}
    \begin{aligned}
        \hat{\vartheta}^{h_1}&= i\tau_2, \qquad\hat{\vartheta}^{h_2}= -i\tau_3\\
           \hat{\vartheta}^{r_1}&= \sin \psi\tau_1- \cos \psi \, \tau_2, \qquad\hat{\vartheta}^{r_2}&= d\psi+ \tau_3.
    \end{aligned}
\end{equation}
The factors of $i$ are needed so that the $H_2$ metric has the correct sign for the curvature tensors in our conventions.

The Killing spinor in these coordinates takes the following form (see Appendix \ref{app:killing-spinor} for the details of derivation):
\begin{equation}
 \epsilon=e^{-\frac{u}{2}\mathcal{I}\Gamma_u}e^{-\frac{v}{2}\mathcal{I}\Gamma_v} e^{-\frac{\psi}{2}\mathcal{I}\Gamma_{r_2}}  e^{\frac{\alpha_1}{2}\Gamma_{uX_1}}  e^{\frac{\alpha_2}{2}\Gamma_{uX_2}} e^{\frac{\beta_1}{2}\Gamma_{vY_1}}  e^{\frac{\beta_2}{2}\Gamma_{vY_2}} \; e^{-\chi_i B_{i}}\epsilon_0,
\end{equation}
where $\mathcal{I} \equiv \Gamma_{u \tau \rho \alpha_1 \alpha_2}$, and $\chi_i$ are defined as the exponential coordinates for the group element $g$ as
\begin{equation}
    g = e^{\chi_i L_i},
\end{equation}
and $B_i$ are the Clifford representatives of the $SO(3,\mathbb{C})$ generators. They are given by
\begin{equation}
\begin{aligned}
    B_1&=\frac{1}{2}(\Gamma_{h_1 h_2}+ \Gamma_{r_1 r_2}),\\
    B_2&=-\frac{1}{2}\mathcal{I}(\Gamma_{r_1}- i \Gamma_{h_1}),\\
    B_3&=\frac{1}{2}\mathcal{I}(\Gamma_{r_2}- i \Gamma_{h_2}).
\end{aligned}
\end{equation}

The projection conditions on the constant spinors which generate the residual supersymmetries are 
\begin{equation} \label{eq:projections}
\begin{aligned}
      \left(\Gamma_{h_p}+i \Gamma_{r_p}\right) \eta_0=0, \qquad p=1,2,
\end{aligned}
\end{equation}
or equivalently
\begin{equation}
    B_{i}\, \eta_0=0, \qquad i=1,2,3.
\end{equation}
The total number of independent complex components in $\eta_0$ is 4. This greatly simplifies the Killing spinors associated to the residual supersymmetries:
\begin{equation}\label{KillingExp}
 \eta=e^{-\frac{u}{2}\mathcal{I}\Gamma_u}e^{-\frac{v}{2}\mathcal{I}\Gamma_v} e^{-\frac{\psi}{2}\mathcal{I}\Gamma_{r_2}}  e^{\frac{\alpha_1}{2}\Gamma_{uX_1}}  e^{\frac{\alpha_2}{2}\Gamma_{uX_2}} e^{\frac{\beta_1}{2}\Gamma_{vY_1}}  e^{\frac{\beta_2}{2}\Gamma_{vY_2}} \eta_0.
\end{equation}

We will restrict our attention to two kinds of embedding ansatze, one where the brane wraps $S^2_Y$ and $u=0$, and the other where $S^2_X$ and $v=0$. These both preserve the bosonic $SO(3)_X\times SO(3)_Y$ symmetries. These ansatze are analogous to the sphere and $AdS$ giant graviton solutions which wrap $S^3\subset S^5$ or $S^3\subset AdS_5$, for antisymmetric or symmetric representations, respectively. The remaining coordinates of the brane will wrap a curve $\mathcal{C}$ in the transverse space $(v,\psi, g)$ or $(u,\psi,g)$. 

The BPS conditions on the brane arise from the $\kappa$-symmetry conditions \cite{Gutowski:1999tu,Drukker:2006zk}
\begin{equation}
\begin{aligned}
  \Gamma_\kappa\eta&= \Gamma_{\mathcal{C}}\Gamma_{Y_1 Y_2}\eta= \sqrt{g_{\mathcal{C}}}\,\eta \qquad u=0,\\
     \Gamma_\kappa\eta&= \Gamma_{\mathcal{C}}\Gamma_{X_1 X_2}\eta= \sqrt{g_{\mathcal{C}}}\,\eta \qquad v=0,
\end{aligned}
\end{equation}
where $ \Gamma_{\mathcal{C}}$ is used to denote the Clifford algebra element denoting the normalized volume element of the brane along $\mathcal{C}$. Because $\Gamma_{\mathcal{C}}$ is a unit tangent bivector to a plane it can be written as
\begin{equation}
\Gamma_{\mathcal{C}}= \sum_{A<B} \mathcal{P}_{AB} \Gamma_{AB},\qquad \frac{1}{2}\mathcal{P}_{AB}\mathcal{P}^{AB}=1,
\end{equation}
where $\mathcal{P}$ is a two-form satisfying a set of Pl\"ucker relations
\begin{equation}
    \mathcal{P}\wedge \mathcal{P}=0,
\end{equation}
which is equivalent to saying that $\mathcal{P}=\xi_1\wedge \xi_2$ for some orthonormal tangent vectors $\xi_{1,2}$.

For concreteness we will study the $u=0$ branch of solutions in complete detail, the analysis for $v=0$ will be reproduced in Appendix~\ref{app:AdS giants}. For $u=0$ the Killing spinor can be chosen to be
\begin{equation}
 \eta=e^{-\frac{v}{2}\mathcal{I}\Gamma_v} e^{-\frac{\psi}{2}\mathcal{I}\Gamma_{r_2}}  e^{\frac{\beta_1}{2}\Gamma_{vY_1}}  e^{\frac{\beta_2}{2}\Gamma_{vY_2}} \eta_0,
\end{equation}
by putting $\alpha_1=\alpha_2=0$. In practice we can place $\beta_{1,2}$ to be at the north pole because the symmetries of the embedding we must lead to the same BPS equations at all points on the wrapped sphere. Rotations that move the north pole of $S^2_Y$ preserve the residual supersymmetries, but those rotations can be reabsorbed into redefinitions of $\eta_0$.

The simplified set of necessary conditions \eqref{eq:projections} on the components $\mathcal{P}_{AB}$ are\footnote{Here we have used the fact that $\Pi_D \eta_0 = \eta_0$.}
\begin{equation} \label{eq:projection-conditions}
\begin{aligned}
    (1-\Pi_D)\,e^{\frac{\psi}{2}\mathcal{I}\Gamma_{r_2}} e^{\frac{v}{2}\mathcal{I}\Gamma_v}\Gamma_{\mathcal{C}}\Gamma_{Y_1 Y_2}e^{-\frac{v}{2}\mathcal{I}\Gamma_v} e^{-\frac{\psi}{2}\mathcal{I}\Gamma_{r_2}}  \Pi_D&=0,\\
      \Pi_D \,e^{\frac{\psi}{2}\mathcal{I}\Gamma_{r_2}} e^{\frac{v}{2}\mathcal{I}\Gamma_v}\Gamma_{\mathcal{C}}\Gamma_{Y_1 Y_2}e^{-\frac{v}{2}\mathcal{I}\Gamma_v} e^{-\frac{\psi}{2}\mathcal{I}\Gamma_{r_2}}  \Pi_D&=\sqrt{g_{\mathcal{C}}}\,\Pi_D,
\end{aligned}
\end{equation}
where the residual spinor projector is
\begin{equation}
 \Pi_D=\frac14(1-i\Gamma_{h_1 r_1})(1-i\Gamma_{h_2 r_2})
 =\frac14(1-i\Gamma_{h_1 r_1}-i \Gamma_{h_2 r_2}+\Gamma_{h_1 h_2 r_1 r_2}).
\end{equation}
The factors in the brackets commute, and these projection conditions leave quarter of the components of $\eps_0$.

The explicit form of the projection equations \eqref{eq:projection-conditions} turns out to be quite bulky and not very illustrative, and the reader can find them in the Appendix~\ref{app:spin-connection}. However, these equations can be cast into more elegant form as follows:
four of the six homogeneous equations \eqref{sphere-giant-kappa-eq} can be row reduced into the form
\begin{equation}
   \iota_\alpha \mathcal{P}= \alpha^A \mathcal{P}_{AB}=0,
\end{equation}
for a $\alpha$ which has the explicit coordinate form:
\begin{equation}
    \alpha= i \cos v \sin \psi \vartheta^{h_2}- \cos \psi \sin v \vartheta^{v}- \sin \psi \vartheta^{r_2}.
\end{equation}
An important property of $\alpha$ follows from plugging in the explicit expressions for the frames:
\begin{equation}
   \alpha= d( \cos v\, \cos \psi) \equiv d k. 
\end{equation}
Pulling back on the worldvolume implies that $k$ is constant on the brane:
\begin{equation}
    \iota_{\alpha} \mathcal{P}=0= \iota^* dk=0.
\end{equation}
The remaining two homogeneous equations can be written using the following two-forms:
\begin{equation}
\begin{aligned}  \,\Sigma_{1}&=d(\cos v\,\sin \psi\, \tau_3)= i \sin v \sin \psi \,\vartheta^{h_2} \wedge \vartheta^v-i\,\vartheta^{h_1}\wedge \vartheta^{r_1}-i \cos \psi \, \vartheta^{h_2}\wedge \vartheta^{r_2}, \\
    \Sigma_2&=  d\left(\sin v \, \tau_1\right)= \frac{1}{\sin \psi}\left[\vartheta^v \wedge \vartheta^{r_1}-i \cos v \cos \psi \,\vartheta^v \wedge \vartheta^{h_1}-\sin v \sin \psi \, \vartheta^{h_1} \wedge \vartheta^{h_2}\right],
\end{aligned}
\end{equation}
and the system of equations \eqref{sphere-giant-kappa-eq} acquires the form
\begin{equation}
    \iota^* \alpha=0, \qquad \iota^* \Sigma_1=0, \qquad \iota^* \Sigma_2 =0.
\end{equation}
Since we are working on a subspace where effectively $\alpha=0$ we can eliminate one of the covectors $\vartheta^v$.
\begin{equation}
    \alpha=0 \quad \Rightarrow \quad  \vartheta^v= \frac{i \cos v \sin \psi \,\vartheta^{h_2}-\sin \psi \, \vartheta^{r_2}}{\sin v \cos \psi}\qquad\text{on the curve }\mathcal{C}.
\end{equation}
Then the reduced forms can be reexpressed in the coordinate basis:
\begin{equation}
\begin{aligned}
      \Sigma_1&= -\vartheta^{h_1}\wedge \vartheta^{r_1}- \sec \psi \,\vartheta^{h_2}\wedge \vartheta^{r_2},\\
      \Sigma_2&= \frac{1}{\cos \psi \sin v}\left[(i \cos v \,\vartheta^{h_2}-\vartheta^{r_2})\wedge\vartheta^{r_1}- \cos \psi  \,\vartheta^{h_1}\wedge(\vartheta^{h_2}+ i \cos v\, \vartheta^{r_2})\right].
\end{aligned}
\end{equation}
To make the structure cleaner we can do a change of basis within the solution space to 
\begin{equation}
   \begin{aligned}
       \varepsilon^1&= \vartheta^{h_1},\qquad \varepsilon^2= \vartheta^{r_1},\\
       \varepsilon^3&= \frac{\vartheta^{h_2}+ i \cos v\, \vartheta^{r_2}}{\sin v},\qquad \varepsilon^4 =\frac{i \cos v \,\vartheta^{h_2}-\vartheta^{r_2}}{\cos \psi \sin v}.
   \end{aligned} 
\end{equation}
In this basis we have:
\begin{equation}
\begin{aligned}
      \Sigma_1&=- \left[\varepsilon^1\wedge \varepsilon^2 -\varepsilon^3\wedge \varepsilon^4 \right],\\
      \Sigma_2&= -\left[\varepsilon^1\wedge \varepsilon^3+ \varepsilon^2\wedge \varepsilon^4\right].
\end{aligned}
\end{equation}
These equations only hold within the kernel of $\alpha$.
\subsection{Calibration conditions}

We have just shown that the BPS equations are equivalent to the following conditions on the curve $\mathcal{C}$:
\begin{equation}
    \iota^* \alpha= \iota^* \Sigma_1=\iota^*\Sigma_2=0.
\end{equation}
The forms $\Sigma_{1,2}$ on the subspace normal to the curve are non-degenerate and closed and they define a symplectic structure.  $\Sigma_1$ and $\Sigma_2$ are also perpendicular to each other in the sense that $\Sigma_1^{AB}(\Sigma_2)_{AB}=0$. Defining the Clifford elements $\Gamma_{\Sigma_1},\Gamma_{\Sigma_2} $ in the obvious way\footnote{We choose the following normalization: $\Gamma_{\Sigma_{i}}=\frac{1}{8}(\Sigma_{i})_{ab}\Gamma_{ab}$.} we find that the symplectic structures form a quaternion algebra:
\begin{equation} [\Gamma_{\Sigma_i},\Gamma_{\Sigma_j}]= \epsilon_{ijk}\Gamma_{\Sigma_k},
\end{equation}
and that the third symplectic form is $\Sigma_3=\varepsilon^1\wedge \varepsilon^4 -\varepsilon^2 \wedge\varepsilon^3$. This form is not closed and this will be very important for us. This is similar to a hyper-Kahler structure. It turns out that because the pullback of $\Sigma_1$ and $\Sigma_2$ are zero on the curve (and they are orthogonal), we cannot have $i^* \Sigma_3=0$ so the only possibility is that 
\begin{equation}
    \iota^*\Sigma_3= \iota^*\mathcal{P}= \text{vol}_{\mathcal{C}}.
\end{equation}
This condition implies that the curve spans a calibrated cycle w.r.t. the form $\Sigma_3$.
Note that it does not imply that $ \mathcal{P}=\Sigma_3$, because $\Sigma_3 \wedge \Sigma_3\neq 0$.  This additional symplectic form defines a complex structure by raising one of the indices $\mathcal{J}^A_B= (\Sigma_3)^A_B$, and it satisfies $\mathcal{J}^2=-\mathbb{I}$. Acting on the $\varepsilon^i$ basis it is given by 
\begin{equation}
   \mathcal{J}= \left(
\begin{array}{cccc}
 0 & 0 & 0 & 1 \\
 0 & 0 & -1 & 0 \\
 0 & +1 & 0 & 0 \\
 -1 & 0 & 0 & 0 \\
\end{array}
\right) .
\end{equation}
This defines complex coordinates for the coframe
\begin{equation}
\begin{aligned}
   \zeta_1&= \varepsilon^1  +i \varepsilon^4, \\
   \zeta_2&= \varepsilon^2  -i \varepsilon^3,\\
   \Omega^{(2,0)} &\sim \Sigma_1 - i \Sigma_2 \sim \zeta_1 \wedge \zeta_2,\\
        \Omega^{(0,2)} &\sim \Sigma_1 + i \Sigma_2 \sim \bar{\zeta}_1 \wedge \bar{\zeta}_2,\\
        \Omega^{(1,1)} &= \Sigma_3 \sim \zeta_1 \wedge \bar{\zeta}_1 + \zeta_2 \wedge \bar{\zeta}_2.
\end{aligned}
\end{equation}
In other words the BPS equations say that $\mathcal{P}$ is a $(1,1)$-form relative to the complex structure defined from $\Sigma_3$ within the subspace orthogonal to $\alpha$. Now we can finally choose complex coordinates on $\mathcal{C}$. Because $\mathcal{P}$ can only have components along the directions spanned by $\Omega^{(1,1)}$, the remaining Pl\"ucker relation imply that the embedding is holomorphic
\begin{equation}\label{eq:holomorphic-BPS}
 i^* \zeta_a ( \partial_{\bar{z}} )=i^* \bar{\zeta}_a ( \partial_{z} )=0.
\end{equation}

\subsection{Holomorphic factorization and gauged WZW model}
The BPS equations allow us to eliminate three of the embedding coordinates of the curve. One choice is to eliminate $\psi, v$ in favor of the Maurer-Cartan fields for the twisted translation, and we can additionally eliminate one of the Maurer-Cartan forms in terms of the others. This is particularly useful because the flatness conditions for the Maurer-Cartan fields can be integrated explicitly once the BPS constraints are imposed. 

Using the expressions for the coframes in terms of Maurer-Cartan forms, the complex forms take the form:
\begin{equation}
\begin{aligned}
\zeta_1&= i\left(\tau_2+ \csc \psi dv\right),\\
\zeta_2&=\cos v \,(\sin \psi\tau_1 -\cos \psi\tau_2 - \cot \psi dv)- \sin v\,\tau_3 .
\end{aligned}
\end{equation}
Pulling back $\zeta_1, \zeta_2$ gives constraint equations for the embedding functions $v,\psi$.
The constraints are particularly nice after introducing the following variables
\begin{align}
    \sin v&= \sqrt{1-k^2} \sin \theta= \ell_0 \sin \theta,\\
    \tau_{3} &= \cos \theta \left( \mu dz+ \overline{\mu} \,d\overline{z}\right),
\end{align}
after which we can solve for the solve for the components of the connection as follows
\begin{equation}
\begin{aligned}
   \tau_{2, \bar{z}}&=- \partial_{\bar{z}}\theta, \qquad\tau_{1, \bar{z}}=\sin \theta \,\overline{\mu},\\
    \tau_{2, z}&=\partial_{z}\theta, \qquad\tau_{1, z}=- \sin \theta \,
    \mu.
\end{aligned}
\end{equation}
Here $\tau_{i, z}$ is the pullback of the Maurer-Cartan form to the curve $\mathcal{C}$.

The components of the $SL(2,\mathbb{C})$ connection are: 
\begin{equation}\label{flatC}
\begin{aligned}
   A_{\bar{z}}  = g^{-1}(z, \bar{z}) \partial_{\bar{z}}g(z,\bar{z})&= \sin \theta\,\bar{\mu}L_1 + \cos\theta \bar{\mu} L_3- \partial_{\bar{z}}\theta L_2,\\
    A_{z}  =    g^{-1}(z, \bar{z}) \partial_{z}g(z,\bar{z})&= -\sin \theta\,\mu\,L_1+ \cos \theta \, \mu L_3+ \partial_z  \theta L_2.
\end{aligned}
\end{equation}
The flatness of this connection implies the following relations for the functions $\theta, \mu, \overline{\mu}$:
\begin{equation}\label{flat}
\begin{aligned}
\partial_{\bar{z}}T&=\partial_z \overline{T}=0\qquad \Rightarrow \qquad  \partial_{z}\partial_{\bar{z}} \theta-\frac{1}{2} \mu \bar{\mu} \sin 2\theta=0,\\
      T&= (\partial_z \theta)^2+\frac{1}{4} \mu^2 \sin^2 2\theta ,\quad
      \overline{T}= (\partial_{\bar{z}} \theta)^2+\frac{1}{4} \bar{\mu}^2 \sin^2 2\theta.
\end{aligned}
\end{equation}
In practice we will not solve these differential equations but will instead find solutions algebraically by making a set of assumptions on the analytic properties of the embeddings. The idea is that the equations for $g(z,\overline{z})$ can be integrated, but the remaining solution space is overdetermined. The explicit form of the solution for $g$ following from the constraints is:
\begin{equation}
    g(z, \bar{z})= \Gamma_+(z)\, e^{\bar{\sigma} L_3} \,e^{-\theta L_2}= \Gamma_-(\bar{z})\, e^{\sigma L_3} \,e^{\theta L_2},
\end{equation}
for an arbitrary (anti)-holomorphic maps $\Gamma_+(z), \,\Gamma_-(\overline{z})$ and $\partial_{z} \sigma= \mu$, $\partial_{\bar{z}} \bar{\sigma}= \bar{\mu}$. At this point the barred and unbarred expression should be understood as being independent functions and not related by complex conjugation. To eliminate $\Gamma_-(\bar{z})$ we need to impose a reality condition on $g$ which take to be:
\begin{equation}
\begin{aligned}
    L_3^{-1} A_z^* L_3= A_{\bar{z}} \quad  \Rightarrow\quad \theta=\theta^*,\quad\mu^*= -\bar{\mu}.
\end{aligned}
\end{equation}
This reality condition is chosen to make the embedding into $H_2$ real.
$\Gamma_{-}(\bar{z})$ is determined from $\Gamma_+(z)$ as from the formula:
\begin{equation}
      \Gamma_-(z^*)= L_3 \,
\Gamma_+(z)^*L_3^{-1},
\end{equation}
and the functions $\mu$ and $\theta$ are determined from the connecting matrix:
\begin{equation} \label{def:connecting-matrix}
   M \equiv \Gamma_-(\bar{z})^{-1} \Gamma_+(z)= e^{\sigma L_3}e^{2\theta L_2}e^{-\bar{\sigma} L_3}.
\end{equation}

The procedure to generate solutions is then to choose a holomorphic curve $\Gamma_+: \mathcal{C} \rightarrow SO(3, \mathbb{C})$ from some Riemann surface with prescribed singularities. The simplest family is $ \mathcal{C}= \mathbb{CP}^1/{\{p_1, p_2,\dots, p_n}\}$ for some finite set of punctures. The poles of the curve map to the asymptotic regions of the solution and their residues encode the relation between the parameters of the curve and the charges of the external operators. After the curve with the correct boundary behavior is chosen, the remaining embedding coordinates are read-off using the connecting formula.

Now, let us mention the connection to gauged Wess-Zumino-Witten model, which can be seen as follows: using the connecting matrix \eqref{def:connecting-matrix}, one may construct holomorphic and anti-holomorphic currents as
\begin{equation}
    J_z \equiv M^{-1} \partial_z M = \Gamma_+^{-1} \partial_z \Gamma_+, \qquad \bar{J}_{\bar{z}}  \equiv (\partial_{\bar{z} }M)M^{-1} = -\Gamma_-^{-1} \partial_{\bar{z}} \Gamma_-.
\end{equation}
Then, by the construction the current is conserved:
\begin{equation}
    \partial_{\bar{z}} J_{z}= \partial_{z} \bar{J}_{{\bar{z}}}  = 0.
\end{equation}
Writing $J_z = J_z^i L_i$, and using the explicit form of the connecting matrix \eqref{def:connecting-matrix}, one obtains
\begin{equation}
    J^3_{z} = \mu \cos2\theta -\partial_z \bar\sigma , \qquad \bar J_{\bar z } = \partial_{\bar z} \sigma -\bar \mu \cos2\theta.
\end{equation}
Using the gauge symmetry
\begin{equation}
    \Gamma_+(z) \to \Gamma_+(z) e^{-\alpha(z) L_3}, \qquad \bar\sigma \to \bar \sigma +\alpha(z),
\end{equation}
under which the group element $g$ is unchanged, and the current transforms as
\begin{equation}
    \begin{aligned}
        J_z &\to e^{\alpha L_3} J_z e^{-\alpha L_3} - \partial_z \alpha \, L_3,\\
        J^3_{z} &\to J^3_z - \partial_z \alpha,
    \end{aligned}
\end{equation}
one can always choose $\alpha(z)$ locally such that $J^3_z=0$, and the same applies for the anti-holomorphic part. Therefore, we have obtained that the current components satisfy
\begin{equation}
    \begin{aligned}
        \partial_{\bar{z}} J_{z} &= \partial_{z} \bar{J}_{{\bar{z}}}  = 0,\\
        J_z^3 &= \bar J_{\bar z}^3=0,
    \end{aligned}
\end{equation}
which are the equations of motion of the complexified $G/H=SL(2,\mathbb{C})/\mathbb{C}^*$ gauged WZW model~\cite{Gawedzki:2001ye}. 

Moreover, the identification extends further if one considers the stress tensor of the coset model
\begin{equation}
    T_{G/H} = \frac{1}{4} \big[ (J^1_z)^2 + (J_z^2)^2  \big] = (\partial_z \theta)^2 + \frac{1}{4} \mu^2 \sin^2 2\theta,
\end{equation}
which coincides exactly with the \eqref{flat} (again, the same applies for the anti-holomorphic part). Therefore, the flatness 
conditions \eqref{flat} can be written as stress-energy tensor conservation of the coset model:
\begin{equation}
    \partial_z \bar T_{G/H} = \partial_{\bar z} T_{G/H} =0.
\end{equation}
Evidently, this model is classically integrable: one can introduce here the spectral parameter $\xi$  by generalizing the flat connection \eqref{flatC} by defining the flat Lax current:
\begin{align}
    B_{z}  =     \mu\cos 2\theta \,  L_3+\xi\,\left(2\theta_{z}  \,  L_2 -\mu\,\sin 2\theta\,L_1\right).
\end{align}

\subsection{Action functional}

The euclidean form of the D3-brane action
\begin{equation}
    S_{D3}^E = \frac{N}{2\pi^2} \int d^4 \sigma (\sqrt{g}-i P[C_4]).
\end{equation}
For the volume form one has
\begin{equation}
    d^4 \sigma \sqrt{g} = \sin^2\nu \,\text{vol}_C \wedge \text{vol}(S_Y^2), \qquad \iota^* \Sigma_3 = \text{vol}_{C},
\end{equation}
and the relevant part of the $C_4$ is
\begin{equation}
    C_4^{(S^5)} = \bigg( \frac{\nu}{2} -\frac{1}{8} \sin 4\nu  \bigg) \text{vol}(S_R^2) \wedge \text{vol}(S_Y^2),
\end{equation}
the on-shell action can be rewritten as\footnote{$\omega^{r_1 r_2}$ is the spin connection of $S^2_R$.}
\begin{equation} \label{eq:action-BPS}
    \begin{aligned}
        S_{D3} =  \frac{2N}{\pi} \int_C \iota^* \Phi,\qquad \text{where} \quad 
        \Phi \equiv  -i d\left[\left(\frac{v}{2}-\frac{1}{4}\sin(2v)\right)\omega^{r_1 r_2}\right] \equiv -i d V_Y. 
    \end{aligned}
\end{equation}

The equalities above only hold modulo $\alpha$. Clearly the form $\Phi$ is closed (and locally exact in this gauge) modulo 
$\alpha$ (which is zero on the curve $\mathcal{C}$):
\begin{equation}
    d\Phi= 0\quad\text{mod} \,\alpha.
\end{equation}

 The fact that this form is closed also follows from the Killing spinor equations and the generalized calibration condition \cite{Gutowski:1999tu}, and it can be taken as a consistency check of the construction. In particular the curve $\mathcal{C}$ is a (generalized) calibrated surface with calibration form $\Phi$.

\section{Particular solutions}\label{sec:particular-solutions}
In this section we will present explicit solutions to the BPS equations corresponding to two and three point correlators of sphere giant graviton operators. We will focus on the case where the curve $\mathcal{C}$ has the topology of a sphere with two or three punctures.  It will also be useful to compute the form of the solution near an puncture of the curve. 

\subsection{Cylinder near a puncture}

The $\theta$-$\mu$ system can be integrated completely near a cylindrical boundary. For a pole at $z=z_a$ we may take the holomorphic coordinate $w=\log(z-z_a)= t+ i \chi$. If the surface looks like a long cylinder then we may assume that the embedding is independent of $t$. Using $\partial_w= -\frac{i}{2}\partial_\chi$ on constant $t$ the flatness conditions~\eqref{flat} reduce to \footnote{Note that $\mu$ is a one-form so its coordinate expression in the $w$ coordinates differs from the one in the $z$ coordinates, i.e. $\mu_{w} dw = (z-z_a)\mu_z dz$ .}
\begin{equation}
\begin{aligned}
 \frac{\partial_\chi (\mu -\bar{\mu})}{ (\mu -\bar{\mu})}&=-2 \partial_\chi\theta\cot \theta , \qquad
 \frac{\partial_\chi (\mu +\bar{\mu})}{ (\mu +\bar{\mu})}&=2 \partial_\chi\theta\tan \theta, \\
\Rightarrow  \mu + \bar{\mu}&= \frac{A_1}{\cos^2 \theta},\qquad
  \mu - \bar{\mu}= \frac{A_2}{\sin^2 \theta}.
\end{aligned}
\end{equation}

The solution with $A_2\neq0$ has a singularity at $\theta=0$ but we want the wrapped $S^2$ to shrink off smoothly there so $A_2=0$. The reality conditions then imply 
\begin{equation}
    \mu= -\frac{i}{2} \frac{c_1}{\cos^2\theta},
\end{equation}
for a real constant $c_1$.

Now, plugging the expression above for $\mu$ into the sine-Gordon equation gives
\begin{equation}
     \theta'' + c_1^2 \frac{\sin\theta}{ \cos^3\theta} =0,
\end{equation}
where primes denote derivatives with respect to $\chi$.
The substitution $y=\sin\theta$ gives $y''+c_2^2y=0$, where
$c_2^2=\theta'^2+c_1^2/\cos^2\theta$ is the conserved first integral.
Choosing $y(0)=0$ and maximum $y=\sin\theta_a$ yields
$y=\sin\theta_a\sin(c_2\chi)$. A single cover of the three-sphere
with $0\leq\chi\leq\pi$ fixes $c_2=1$, giving
\begin{equation}
    \begin{aligned} \label{cylinder-solution}
        \mu = \bar\mu = -\frac{-i}{2} \frac{\cos\theta_a}{\cos^2\theta},\qquad 
       \partial_\chi \theta = \frac{\sin\theta_a \cos\chi}{\cos\theta},\qquad 
        \sin\theta = \sin\theta_a \sin \chi.
    \end{aligned}
\end{equation}
These formulas will be useful later for computing the contributions to the action from the asymptotic boundaries of the brane.

\subsection{Two punctures} \label{subsec:two-punctures}

The simplest class of solutions are those corresponding to a sphere with two punctures
\begin{equation}
    \Sigma=\mathbb{CP}^1\setminus\{0,\infty\},
\end{equation}
for which we introduce cylindrical coordinates
\begin{equation}
    w=\log z=t+i\chi,
    \qquad
    \bar w=\log\bar z=t-i\chi .
\end{equation}
We choose the holomorphic and anti-holomorphic curves:
\begin{equation}
    \Gamma_+(z)=e^{-iL_2\log z},\qquad\Gamma_-(\bar z)=e^{-iL_2\log\bar z}.
\end{equation}
Their connecting matrix is
\begin{align}
    \Gamma_-^{-1}(\bar z)\Gamma_+(z)&=e^{iL_2\log\bar z}e^{-iL_2\log z}=e^{iL_2(\log\bar z-\log z)}=e^{2\chi L_2}.
\end{align}
Comparing with the general factorization
\begin{equation}
    \Gamma_-^{-1}(\bar z)\Gamma_+(z)=e^{\sigma L_3}e^{2\theta L_2}e^{-\bar\sigma L_3},
\end{equation}
we may choose
\begin{equation}
    \theta=\chi,\qquad\sigma=\bar\sigma=0.
\end{equation}
From this we can easily find the twisted translation generator that parametrizes the solution:
\begin{align}
    g(t,\chi)&= e^{-iL_2(t+i\chi)}e^{-\chi L_2}=e^{-it L_2}.
\end{align} \label{g_2pt}
Acting with this group element on reference vectors $\bh_0$ and $\bn_0$, we find
\begin{equation}
    \bh=g \bh_0
    =
    \begin{pmatrix}
        \cosh t\\
        0\\
        -i\sinh t
    \end{pmatrix},
\end{equation}
and
\begin{equation}
    \bn=g \bn_0
    =
    \begin{pmatrix}
        \cosh t\cos\psi\\
        \sin\psi\\
        -i\sinh t\cos\psi
    \end{pmatrix}=g\cdot\begin{pmatrix}
        \cos \psi & -\sin \psi &0\\
        \sin \psi& \cos \psi& 0\\
        0&0&1
    \end{pmatrix}\cdot g^{-1}\,\boldsymbol{h}.
\end{equation}
In Euclidean signature the solution is complex, but after going to Lorentzian signature $\boldsymbol{h}$ becomes a timelike geodesic in $AdS_2$ and $\boldsymbol{n}$ is a rotating point for each value of $\psi$. The function $\psi$ can only depend on $\chi$ due to the fact that $k$ is conserved. So the worldvolume wraps an $\mathbb{R}\times S^3$ in Lorentz signature, and the solution is a usual sphere giant graviton (see details in the Appendix \ref{app:2pt-sphere-giant}).

\subsection{Three punctures}
A natural ansatz for the three point function solution is to consider holomorphic curves with three poles.  Let $\widetilde{SL(2,\mathbb{C})}$ be the conformal compactification of $SL(2,\mathbb{C})$ which includes the boundary points $\det g=0$. The maps we consider are $\Gamma_+(z):\mathbb{CP}^1\rightarrow \widetilde{SL(2,\mathbb{C})}$ and we expect the poles of $\Gamma_+(z)$ to be the points on the curve which reach the conformal boundary of $\widetilde{SL(2,\mathbb{C})}$. The construction has an additional gauge symmetry which acts by right multiplication by $e^{\alpha(z) L_3}$. This amounts to holomorphic field redefinitions of the auxiliary field $\overline{\sigma}$ :
\begin{equation}
    \overline{\sigma}(z,z^*)\rightarrow \overline{\sigma}(z,z^*)+ \alpha(z),\quad \overline{\mu
    }\rightarrow \overline{\mu}.
\end{equation}
This means that the actual gauge invariant content of $\Gamma_+(z)$ is encoded in a map into the quotient $\widetilde{SL(2,\mathbb{C})}/\mathbb{C}^*\cong \mathbb{CP}^1 \times \mathbb{CP}^1$. The topology of the quotient can be seen as follows. After gauge fixing, these kinds of maps may be parametrized by the columns of the matrix $\Gamma_+(z)$
\begin{equation}
    \Gamma_+(z)=\begin{pmatrix}
        A(z)&B(z)\\
        C(z)&D(z)
    \end{pmatrix}\sim \begin{pmatrix}
       1& \frac{-i}{w_2-w_1}\\
       iw_1(z)&\frac{w_2(z)}{w_2-w_1}
   \end{pmatrix}.
\end{equation}
The rescaled columns are coordinates for $\mathbb{CP}^1\times \mathbb{CP}^1$ which we may take to be $[1:w_1(z)]$ and $[1:w_2(z)]$ in a patch away from $A(z)=0,\, B(z)=0$. This gives a pair of rational maps from $\mathbb{CP}^1$ to $\mathbb{CP}^1$ which we can label by their degrees $(d_1,d_2)$. For rational functions the degrees $(d_1,d_2)$ count the number of poles (or zeros) of $w_1(z)= C(z)/A(z)$ and $w_2(z)= D(z)/B(z)$ respectively. The conformal boundary after the quotient is located at the points in which the two columns become parallel, which is the diagonal $\Delta_{\mathbb{CP}^1}\subset \mathbb{CP}^1\times \mathbb{CP}^1$. The number of points reaching the boundary is the intersection of the curve $\mathcal{C}$ with the diagonal $\Delta_{\mathbb{CP}^1}$ which is specified by the zeros of a polynomial in $z$ of degree $d=d_1+d_2$. 

For three boundary points $d=3$ we have two options $(d_1,d_2)=(1,2)$ of $(d_1,d_2)=(2,1)$, and for concreteness we can take the case $(d_1,d_2)=(1,2)$. The second solution with $(d_1,d_2)=(2,1)$ can be obtained in a similar fashion, with the columns of $\Gamma_+(z)$ permuted. This amounts to the change of sign $\mu \rightarrow -\mu$ and $\overline{\mu} \rightarrow -\overline{\mu}$.\footnote{This follows from comparing the connecting matrices $M(z,z^*)$ for both solutions.} In addition to having the correct analytic structure, the auxiliary map $\Gamma_+(z)$ must be consistent with the reality conditions we chose on the embedding, and in particular we impose that the coordinate $\theta(z, z^*)$ must be real throughout the curve. This condition may be written as a positivity constraint:
\begin{equation}
    \sin^2 \theta= -\frac{4\,\text{Im}\big(w_1(z)\big)\text{Im}\big(w_2(z)\big)}{|w_1(z)-w_2(z)|^2} \geq 0.
\end{equation}
This condition may be solved as follows. Without loss of generality we can chose the worldsheet coordinates on the curve to be $w_1(z)=z$. In that case the positivity constraint can only be satisfied if the poles of $\Gamma_+(z)$ line on the real axis. The residual symmetry preserved by this configurations of poles are real M\"obius maps, which we may use to move the positions of the poles to $z=0,1,\infty$.  After gauge fixing $A(z)=1$ and moving the poles we obtain the following form for the curve:
\begin{align} \Gamma_+(z)&=\begin{pmatrix}
        1& -i F(z)\\
        iz& z F(z)+1
    \end{pmatrix}, \\
    F(z)&= \frac{f_1}{1-z}- \frac{f_0}{z},\quad 1>f_0,f_1 >0.
\end{align} \label{curve_3pt}
The residues are constrained to be real and positive by the reality conditions; the residue at infinity is $f_\infty= 1-(f_0+f_1)$ and reality of $\theta(z,z^*)$ near infinity forces this to be positive as well.

From this curve we may reconstruct the $H_2$ part of the embedding which takes the form:
\begin{align}
\boldsymbol{h}(z,z^*)&=\frac{1}{2\mathbb{D}(z,z^*)}\begin{pmatrix}\frac{f_0}{|z|^2}+ \frac{2 f_1}{|z-1|^2}+ f_\infty\\\\ f_\infty-\frac{f_0}{|z|^2}\\\\-\frac{2 f_1}{|z-1|^2}\end{pmatrix},\\
\mathbb{D}(z,z^*)^2&:=\frac{f_0 f_1}{|z|^2|z-1|^2}+\frac{f_0 f_\infty}{|z|^2}+\frac{f_\infty f_1}{|z-1|^2}= \frac{\sin^2 \theta}{4 \,\text{Im}(z)^2}.
\end{align}
The $S^2$ projection of the embedding is obtained by applying a $\psi$ dependent rotation.
\begin{align}
    \boldsymbol{n}(z,z^*)&= g\cdot\begin{pmatrix}
        \cos \psi & -\sin \psi &0\\
        \sin \psi& \cos \psi& 0\\
        0&0&1
    \end{pmatrix}\cdot g^{-1}\,\boldsymbol{h}(z,z^*),\quad
    \sin \psi= \frac{\ell_0 \cos \theta(z,z^*)}{\sqrt{1-\ell_0^2 \sin^2 \theta}},
\end{align}
where we introduce the $\ell_0^2= 1-k^2$ which is related to the conserved quantity $k$ along the solution. 
More generally we can apply global $SL(2,\mathbb{R})$ transformations to move the  positions on the boundary of $H_2$ to any three points we like.

In order to determine the charges of the operator insertions near each boundary point we can look at the maximum size of the wrapped $S^2$ near each asymptotic region. If we write near the puncture $z-z_a= e^{t+ i \chi}$, then $\frac{\text{Im}(z-z_a)}{|z-z_a|} = \sin \chi$ and 
\begin{equation}
   \sin^2 v(z_a)= \ell_0^2 \sin^2 \theta(t= -\infty, \chi)= 4 \ell_0^2 \sin^2 \chi \, f_a(1-f_a)\leq 4 \ell_0^2 f_a(1-f_a).
\end{equation}
The dictionary between residues and charges can be found by looking near a pole in the two point function solution and using the known relations in global coordinates. This suggests that we should identify the dimension of the operator inserted at $z=z_a$ as follows:
\begin{equation}
    \Delta_a= 4 N \ell_0^2 f_a(1-f_a) \geq 0.
\end{equation}
It will also be useful to introduce the maximum value of $\theta$ around a small arc surrounding a pole to be $\sin\theta_a= 2 \sqrt{f_a(1-f_a)}$.
For three poles the residues are not independent, $f_{0}+ f_1+ f_\infty =1$,  but together with $\ell_0^2$ we get enough parameters to match with the three external operator dimensions. In particular there are two regimes of parameter space $0<\ell_0^2<1$ and $\ell_0^2>1$. We will see later that these are associated to the oscillating and exponential regions in parameter space of the structure constant.

Let us consider a particular curve\footnote{Note that this parametrization differs from the one given in \eqref{curve_3pt} by a M\"obius transformation, that places the punctures at $z=(-1,0,1)$.}
\begin{equation} \label{eq:3pt-curve-sym}
    \Gamma_{+}^{(0)}(z)= \begin{pmatrix}
        1& -\frac{2iz}{3(z^2-1)}\\ \frac{i}{z}& \frac{3z^2-1}{3(z^2-1)}
    \end{pmatrix}.
\end{equation}
Translating the $AdS_2$ embedding in the Poincar\'e coordinates
\begin{equation}
    ds^2 = \frac{dZ^2+dT^2}{Z^2},
\end{equation}
the resulting embedding has the following form in the AdS part:
\begin{figure}[h]
    \centering
    \includegraphics[width=0.85\linewidth]{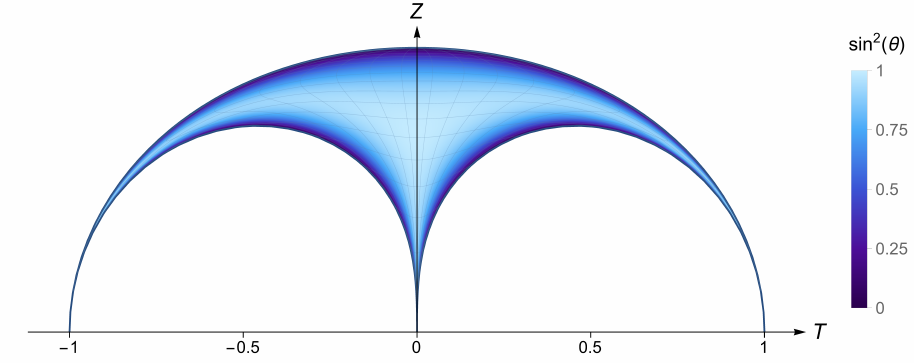}
    \caption{The embedding of the solution in the Poincar\'e $AdS_2$. In the AdS part the embedding is a flat two-dimensional surface, the color gradient here shows the value of $\sin^2\theta$. At each bulk point of this surface the D3-brane wraps $S^2 \subset S^5$. Near insertion points the AdS embedding degenerates into a one-dimensional line and the $S^5$ embedding becomes an $S^3$ as expected from a two-point function solution. }
    \label{fig:3pt-surface}
\end{figure}
The three insertion points are at $T=(-1,0,1)$. At every point of this surface the D3-brane wraps an $S^2$ in the $S^5$ part of the metric, but near the insertions point the brane has only one leg in AdS part and wraps two distinct three-spheres $S^3$ and $\Tilde{S}^3$ in $S^5$. At $T=\pm 1$ the brane wraps the same $S^3$ but rotates in the opposite directions, at $T=0$ the brane wraps another $\Tilde{S}^3$. The two three-spheres has a common $S^2$, which is preserved at every point of the worldvolume (see the details of the derivation in the Appendix \ref{app:coordinate-dependence}).  

The solution \eqref{eq:3pt-curve-sym} can be shown to have equal angular momenta $J_a$ at the insertion points, which gives the symmetric worldvolume depicted in Fig.~\ref{fig:3pt-surface} (for non-equal choice of the angular momenta, one obtains asymmetric worldvolume as in Fig.~\ref{fig:nonequal_charges}). Denoting the common angular momentum as $J$, one finds that the conserved charge is $k^2 = 1-\frac{9J}{8N}$. We will see below that this formula gives the same bound on the charges as the gauge theory result, i.e. we reproduce the oscillating behavior for $J<\frac89N$, while another window $\frac{8}{9} N <J<N$ gives exponentially damped behavior, in agreement with the matrix model results of Sec.\ref{sec: antisym}.

\section{On-shell action}\label{sec:On-shell-action}
To compute the on-shell action we need the pullback of the calibration form $\Phi$. Locally this form is exact but it develops a coordinate singularity whenever $\theta= \frac{\pi}{2}$. These are the places where the reconstruction map from $\Gamma_+(z)$ to $\mu, \theta$ breaks down. The integral can broken down into a sum over boundary contributions where the calibration form has an exact potential, and an a topological contribution which takes into account the winding of the curve into the target space.

Denoting
\begin{equation}
    \begin{aligned}
        k = \cos\nu \cos\psi, \qquad \ell_0^2= 1-k^2,\qquad 
        \sin\nu = \ell_0 \sin\theta, \qquad \cos\nu \sin\psi = \ell_0 \cos\theta,
    \end{aligned}
\end{equation}
away from the coordinate singularities we can represent the pullback of the calibration form as
\begin{equation}\label{eq:calibration-pullback}
\begin{aligned}
\iota^* \Phi =-i\, d\left[  f\left(\theta\right)\left(\frac{k\sin \theta}{\sqrt{1-\ell_0^2 \sin^2 \theta}} \left(\bar{\mu}d\bar{z}-\mu dz\right)+\frac{\ell_0 \cos \theta}{\sqrt{1-\ell_0^2 \sin^2\theta}}(\partial_z \theta dz- \partial_{\bar{z}}\theta d\bar{z})\right)\right],
\end{aligned}
\end{equation}
where
\begin{equation}
    f\left(\theta\right) \equiv  \frac{1}{2}\left(\arcsin(\ell_0 \sin \theta)-\ell_0 \sin \theta \sqrt{1-\ell_0^2 \sin^2 \theta}\right).
\end{equation}
\subsection{Contribution from a puncture}
Near a puncture we  expect that $\dot{\theta}=0+\dots$. If we take the second term in the calibration form it will include a factor 
\begin{equation}
    \partial_w \theta dw- \partial_{\bar{w}}\theta d\bar{w}= i \dot{\theta} d\chi- i \theta' dt,
\end{equation}
and we see that very close to $z_a$ the term which has a differential along $\chi$ vanishes, so the only contribution near a puncture comes from the first term in \eqref{eq:calibration-pullback}. This term can be written as 
\begin{equation}
    V_{\chi}d\chi = -\frac{ik \cos\theta_a}{2} \bigg[ \arcsin (\ell_0 \sin\theta) - \ell_0 \sin\theta \sqrt{1-\ell_0^2 \sin^2\theta}   \bigg] \,\frac{\sin\theta}{\cos^2\theta \sqrt{1-\ell_0^2 \sin^2\theta}} d\chi.
\end{equation}
The parameter $\theta_a$ is the maximum value of $\theta(\chi)$ around the puncture $z_a$. 
For the variable that appears in the integrand $R= \ell_0 \sin \theta$, it convenient to define
\begin{equation}
    R_a \equiv \ell_0 \sin \theta_a,\qquad \ell_a \equiv \ell_0\cos \theta_a.
\end{equation}

Evaluating the integrals, the contributions from the single puncture is
\begin{equation}
    \frac{1}{N}I_{p_a}= \frac{2}{\pi} \oint_{z_a}  V_\chi=i \left( \arctan \frac{\ell_a}{k}-k \ell_a -\left[\arctan \frac{\ell_0}{k} -k\ell_0\right] \right).
\end{equation}

The one form potential $V_\chi$ is singular at $\theta=\pi/2$. This happens because the connecting matrix that gives the reconstruction map becomes independent of $\sigma+\bar{\sigma}$. Nothing special happens at this points, they are just a coordinate singularity. This means that near $\theta=\frac{\pi}{2}$ we should use a different potential $V_\chi^{\text{reg}}$. We then split $\mathcal{C}$ into two patches, one whose boundary is the collection of circles enclosing the punctures plus an oppositely oriented loop around the points where $\theta=\frac{\pi}{2}$, and the loops enclosing $\theta=\frac{\pi}{2}$. The non-exact part of the potential is the spin connection $\omega^{r_1 r_2}$. The difference between the two patches computes a winding number. If $z_s$ are the points on the curve for which $\theta=\pi/2$, they contribute to the action function as follows
\begin{equation}
    \oint_{z_s}\left(V^{\text{reg}}_\chi- V_\chi\right)= \#_s\,f(v_\star)\oint_{z_s} d\chi_s,
\end{equation}
where $\#_s$ is the index of the bundle associated to $V_\chi$ at point $z_s$. The prefactor function is
\begin{equation}
    f\left(v_\star\right)= \frac{1}{2}\left(\arcsin(\ell_0 )-\ell_0 \sqrt{1-\ell_0^2 }\right)= \frac{1}{2}\left(\arctan \frac{\ell_0}{k}- k \ell_0\right).
\end{equation}
In terms of the holomorphic map:
\begin{equation}
\Gamma_+(z)= \begin{pmatrix}
    A(z)&B(z)\\
    C(z)&D(z)
\end{pmatrix},
\end{equation}
the singular points $z_s$ correspond to the zeros of the function
\begin{equation} e^{-i \,\text{Re}(\sigma)} \cos\theta=  A D^*+ B^*C,
\end{equation}
and so the index counts the winding of $\text{Re}(\sigma)$ around each singular point, and the total winding is computed from a contour enclosing all of the singular points. For a holomorphic map with degrees $(d_1,d_2)$ this follows from the leading behavior of the functions at large $|z|$ 
\begin{equation}
  e^{-i \,\text{Re}(\sigma)}= \frac{  A D^*+ B^*C}{|  A D^*+ B^*C|} \simeq e^{i (d_1-d_2)},
\end{equation}
where $d_1,d_2$ are the degrees of the columns of the holomorphic map. This measures the global winding including the winding from the punctures and we must have
\begin{equation}
    d_1-d_2= \sum_s \#_s-n.
\end{equation}
This follows from a relative version of the Lefschetz fixed point theorem.

To compute the total action we just sum over all punctures and include the index contributions. 
Then, the total action for the $(d_1,d_2)=(1,2)$ curve is 
\begin{equation} \label{on-shell-action-k-dependent}
   \frac{1}{N} I_{D3}= i\left[\sum_{a=1}^3\arctan \frac{\ell_a}{k}-\arctan \frac{\ell_0}{k} + k \bigg(  \ell_0 - \sum_a \ell_a  \bigg)\right].
\end{equation}
The action for the $(d_1,d_2)=(2,1)$ is obtained by exchanging $\mu$ with $-\mu$ which changes the overall sign of the action.

\subsection{The boundary terms} \label{sec:sphere-boundary-terms}

For the giant graviton-like configurations, which we are considering, the usual D3-brane action should be supplemented with additional boundary terms for the variational problem of the action to be well-defined. This is because the external operators sourcing the solution are fixed charge states, and inclusion of these boundary terms imposes the Neumann boundary conditions for the D3-branes on the AdS boundary~\cite{Anempodistov:2026dhi}. Here we will work out the form of the boundary terms in the coordinates of the three point solution and evaluate their on-shell value on the solutions.

The reduced action \eqref{eq:action-BPS}
\begin{equation}
    S_{D3} =  \frac{2N}{\pi} \int_C \iota^* \Phi,
\end{equation}
is already restricted to the BPS locus. Therefore the boundary terms should not be derived directly from this expression. One first has to identify the physical $S^5$ isometry angle and its conjugate momentum in the full D3-brane action, and only afterwards impose the BPS conditions.

Let us first deduce the embedding vectors from the cylinder solution \eqref{cylinder-solution}. The connection components read
\begin{equation}
    \begin{aligned}
        A_t = -i \bigg(-\theta' L_2+ \frac{\cos\theta_a}{\cos\theta} L_3  \bigg),\qquad
        A_{\chi} = - \frac{\cos\theta_a \sin\theta}{\cos^2\theta} L_1.
    \end{aligned}
\end{equation}
Introducing an angle $\beta(\chi)$ as
\begin{equation}
    \sin \beta = \frac{\sin \theta_a \cos\chi}{\cos\theta}, \qquad \cos\beta = \frac{\cos\theta_a}{\cos\theta},
\end{equation}
the group element is reconstructed from the connection components as
\begin{equation}
    g(t,\chi) = g_0 e^{-itL_3} e^{\beta(\chi) L_1}. 
\end{equation}
Denoting $\kappa_a^2=1-R_a^2=k^2+\ell_a^2$, setting $g_0=1$, and reverse Wick rotating to Lorentzian time $T$ as $t = i T$, the $AdS_2$ embedding reads
\begin{equation}
    \bh = \begin{pmatrix}
        \cos T\\
        \sin T\\
        0
    \end{pmatrix}.
\end{equation}
The $\Omega_R$ embedding is
\begin{equation}
    X_R = \cos v \, \bn =  \begin{pmatrix}
        k \cos T -\ell_a\sin T  \\
        \ell_a \cos T + k \sin T \\
        R_a \cos\chi
    \end{pmatrix},
\end{equation}
and $\Omega_Y$ embedding is
\begin{equation}
    X_Y = \sin v\, \textbf{y} = R_a \sin \chi \,\textbf{y}, \qquad \textbf{y} \in S^2.
\end{equation}
One can see that the spatial worldvolume of the brane becomes
\begin{equation}
    S^3: \qquad (R_a \cos\chi, \sin\chi \,\textbf{y}), \qquad 0 \leq \chi \leq \pi.
\end{equation}
Using 
\begin{equation}
    \cos \psi_a = \frac{k}{\kappa_a}, \qquad \sin \psi_a = \frac{\ell_a}{\kappa_a},  
\end{equation}
one can rewrite $X_R$ as
\begin{equation}
    X_R  = \begin{pmatrix}
        \kappa_a \cos (\psi_a + T)  \\
        \kappa_a \sin (\psi_a +T) \\
        R_a \cos\chi
    \end{pmatrix}.
\end{equation}
Then, the rotating angle becomes
\begin{equation}
    \varphi = \psi_a + T,
\end{equation}
i.e. it contains a phase shift $\psi_a  = \arctan ({\ell_a}/{k})$.

We now derive the conjugate charge from the full Lorentzian D3-brane action. Introduce the standard spherical giant coordinates
\begin{equation}\label{Rkappa}
    \sin\vartheta_a=R_a,
    \qquad
    \cos\vartheta_a=\kappa_a.
\end{equation}
The $S^5$ metric takes the form
\begin{equation}
    ds^2_{S^5}  =d\vartheta^2+\cos^2\vartheta\,d\varphi^2+\sin^2\vartheta\,d\Omega_3^2.
\end{equation}

For a D3-brane wrapping the $S^3$ at fixed $\vartheta=\vartheta_a$, the Lorentzian DBI plus Wess--Zumino action reduces to \cite{Bissi:2011dc}
\begin{equation}
    L =-N R_a^3\sqrt{1-\kappa_a^2\dot\varphi^2}+N R_a^4\dot\varphi.
\end{equation}
The canonical momentum conjugate to $\varphi$ is
\begin{align}
    J_a=\frac{\partial L}{\partial\dot\varphi}=N\left[\frac{R_a^3\kappa_a^2\dot\varphi}{\sqrt{1-\kappa_a^2\dot\varphi^2}}+R_a^4\right] = N R_a^2,
\end{align}
where the last step follows from setting $\dot\varphi=1$ on the BPS trajectory and using~\eqref{Rkappa}.
Thus
\begin{equation}
    \frac{J_a}{N}=R_a^2=\ell_0^2-\ell_a^2.
\end{equation}

To fix the Neumann boundary conditions, one has to add additional boundary terms into the action \cite{Anempodistov:2026dhi}:
\begin{equation} \label{boundary-terms}
    S_N = S - \, J_a \,\varphi_{a} \Big|_{\rm boundary}.
\end{equation}
Then, continuing to Euclidean signature
\begin{equation}
    T=-iT_E.
\end{equation}
one obtains that the boundary terms give the following contribution to the Euclidean action
\begin{align}
    I_{\rm Legendre}^{(a)}=-iJ_a\left(-iT_E+\psi_a\right) =-J_a T_E-iJ_a \arctan \frac{\ell_a}{k}.
\end{align}
The first term here is the UV-divergent contribution that gives the coordinate dependence \cite{Anempodistov:2026dhi}. To see this one has to evaluate these divergent terms for a particular global solution with three punctures, see the details of this calculation in the Appendix \ref{app:coordinate-dependence}. The second term gives finite contribution to the structure constant.

\subsection{Full action and comparison with SYM correlator}

To compare with the gauge theory calculation we should add the boundary terms that fix the external charges of the operators. As we have shown in the previous subsection, at each puncture the contribution of the boundary terms to the structure constant is: 
\begin{equation}
    I_{\partial,a}= -iJ_a \arctan \frac{\ell_a}{k}.
\end{equation}
Adding these contributions to \eqref{on-shell-action-k-dependent}, the actual quantity to compare with the gauge theory calculations is
\begin{equation} \label{on-shell-action-sphere-prefinal}
     \frac{1}{N} I_{\text{saddle}} \equiv  \frac{1}{N} I_{D3}+ \frac{1}{N}  \sum_{a=1}^3 I_{\partial,a}= i\left[\sum_{a=1}^3\left(1-\frac{J_a}{N}\right)\arctan \frac{\ell_a}{k}-\arctan \frac{\ell_0}{k} \right].
\end{equation}

Notice that in passing from \eqref{on-shell-action-k-dependent} to \eqref{on-shell-action-sphere-prefinal} the term proportional to $k$ disappeared, which results from the following identity:
\begin{equation}
    \ell_0 = \sum_{a=1}^3 \ell_a,
\end{equation}
which can be derived using $\iota^* \Sigma_2=0$, or by mapping back into the bridge variables \eqref{def-bridge}.

The result \eqref{on-shell-action-sphere-prefinal} is the on-shell action for the solution constructed from the holomorphic curve of degree $(d_1,d_2)=(1,2)$ . However, there is also another saddle associated $(d_1,d_2)=(2,1)$ which can be shown to have an on-shell action which is complex conjugate to \eqref{on-shell-action-sphere-prefinal}. Summing the contributions from both saddles, one obtains
\begin{equation} \label{sphere-on-shell-action-final}
    C_{J_1,J_2,J_3}^{\text{gravity}} \sim e^{I_{\text{saddle}}}+e^{I^*_{\text{saddle}}},
\end{equation} 
which is in a precise agreement with the gauge theory result \eqref{eq:matrix-interference}. The formulas are valid in the oscillatory region where $k^2>0$, and going to the exponential region of parameter space requires some analytic continuation from $k^2>0$ to $k^2<0$. In the $k^2<0$ region one should retain only the exponentially damping solution. It is  clear from the gauge theory side how does this selection happens (see Appendix \ref{app:C123} for the details): we have to choose the right integration contour in the semiclassical limit.  So far we do not know what corresponds to  this selection from the D3-brane perspective. Probably this question can be solved only on the level of the semiclassical quantization on the gravity side. We leave this for future investigation.

Ultimately, evaluating the on-shell action we obtain the normalized three-point function
\begin{equation}
    \langle \mathcal{O}_{J_1}(x_1) \mathcal{O}_{J_2}(x_2) \mathcal{O}_{J_3}(x_3) \rangle_{\text{gravity}} \sim 
    \frac{C_{J_1,J_2,J_3}^{\text{gravity}}}{|x_1-x_2|^{J_1+J_2-J_3} |x_1-x_3|^{J_1+J_3-J_2} |x_2-x_3|^{J_2+J_3-J_1}},
\end{equation}
with the structure constant given in \eqref{sphere-on-shell-action-final}, which matches with the gauge theory side.

\section{Some comments on the solutions}\label{sec:comments-on-solutions}
\subsection{Complex metrics and KSW criterion}
Unlike the two point function solutions, we find that the solutions to the BPS equations for the D3-brane action yield embeddings into Euclidean $AdS_5\times S^5$ which are complex and which cannot be turned into any real time brane configuration. This is not surprising: one expects complex configurations to dominate in tunneling processes. Let us return to the saddle corresponding to the $(d_1,d_2)=(1,2)$ holomorphic curve in the $u=0$ branch of solutions. The induced metric on these branes can be written in conformal coordinates as:
\begin{equation}
    \begin{aligned}
    ds^2_{\text{ind}}&= \left[\ell_0^2 \left(4|\partial \theta|^2 + |\mu|^2\sin^2 (2\theta) \right) - 4i\ell_0\sqrt{1-\ell_0^2} \sin(2\theta) \text{Im}(\mu \,\partial^* \theta)\right]dzdz^*+\ell_0^2\sin^2 \theta \;d\Omega_2^2 \\
    &\equiv e^{2\,\boldsymbol{\Omega}(z,z^*)} dz dz^* +\ell_0^2\sin^2 \theta \;d\Omega_2^2.
\end{aligned}
\end{equation}
For real $\theta$ and $\ell_0$ , only the second term is potentially imaginary. In the regime where $\ell_0>1$ the whole induced metric is positive definite, so the metric is real and Euclidean despite the fact that the target space embedding is complex.  This happens to agree with the regime in parameter space where the structure constant has exponentially decaying behavior. 

In the regime where $0<\ell_0<1$ the metric has a non-zero imaginary part which is consistent which the oscillatory region in parameter space. In general, the induced metric on of the wrapped $S^2$ is positive, so the only interesting behavior is found on the conformal factor of the reduced 2d metric on the curve $\boldsymbol{\Omega}$ which satisfies:
\begin{equation}
  2\,  \big|\,\text{Im}\, \boldsymbol{\Omega}(z,z^*)\big|<\arctan\left(\frac{\sqrt{1-\ell_0^2}}{\ell_0}\right)<\frac{\pi}{2}.
\end{equation}
This implies that the induced metric on the brane satisfies the Kontsevich-Segal-Witten (KSW) allowability criterion for complex metrics~\cite{Louko:1995jw,Harlow:2011ny,Witten:2021nzp,Usatyuk:2022afj}
for all physical parameters. Of course this criterion is not enough to determine whether a solution will contribute the D3-brane path integral, since the transverse fluctuations to the brane can have the wrong kinetic terms regardless of this condition. This is the case for the fluctuation of $\ell_0$ for instance. Nevertheless it is still quite curious that the embeddings satisfy the KSW criterion, and it would be interesting to understand its consequences. Determining which saddles contribute to the D3 path integral for a given structure constant is an interesting problem which we hope to return to in future work.

\subsection{Spinning strings and extremal limit}
Holographic calculations of three half-BPS operators in the heavy limit have been considered in the literature before, in particular in the limit $J_i\sim \sqrt{\lambda}\gg 1$ \cite{Zarembo:2010rr, Klose:2011rm,Minahan:2012fh,Janik:2011bd}. One of the main complications in these studies is the fact that the $S^5$ contributions to the string action depend on details of the vertex operators/wavefunction factors describing the dual operator. This can be seen already at the level of the BPS equations for the fundamental string. Since the correlator cannot have any $\sqrt{\lambda}$ dependence the only worldsheets consistent with the supersymmetry of the three point function are null worldsheets for which the Nambu-Goto action vanishes; it is also expected that the boundary terms needed for a well defined variational principle in this case can only lead to kinematic factors.  This should be contrasted with the case of three giant operators where classical action already gives the correct asymptotics of the correlator independent of the precise details of the wavefunction of the operator. Those details are captured by subleading terms in the $1/N$ expansion around the saddle point. It would be very interesting to consider such corrections in the D3-brane path integral in order to compare with the matrix model calculation. For instance a natural question is to determine the precise wavefunction needed to reproduce Schur polynomial correlators. One consequence of the distinction above between string and giant correlators is that the asymptotics computed from the D3-brane action cannot be analytically continued to the string regime.\footnote{On the other hand the all light correlator should be reproduced from the correlation functions of $\det(z-Z)^n$ as analytic function of $n$ using the replica trick which is somewhat reminiscent of the giant graviton expansion. }

Another interesting limit is the extremal limit. To access the extremal cases, let us first parametrize the curve as
\begin{align} \Gamma_+(z)=\begin{pmatrix}
        1& -i z F(z)\\
        i/z& 1+F(z)
    \end{pmatrix}, \qquad 
    F(z)= \frac{b_1b_2}{Q(z-1)}- \frac{b_2 b_3}{Q (z+1)},
\end{align} \label{curve-ext}
where $b_i$ are the bridge lengths related to the angular momenta as in \eqref{def-bridge}, and $Q \equiv b_1b_2+b_2 b_3 + b_1 b_3$. The parametrization of the curve given here differs from the one given in \eqref{curve_3pt} by a M\"obius transformation that takes the punctures at $(0,1,\infty)$ to $(-1,0,1)$. In terms of $b_i$, one has
\begin{equation}
    \ell_0^2 = \frac{Q^2}{4b_1b_2b_3}, \qquad k^2=1-\ell_0^2.
\end{equation}
To reach the extremal limit, we take the following limit
\begin{equation} \label{extremal_limit}
    j_3 = j_1+j_2-2\eps, \qquad \eps \to 0,
\end{equation}
under which one has
\begin{equation}
    b_1 \approx j_2-\eps, \qquad b_2 \approx j_1-\eps, \qquad b_3 \approx \eps,
\end{equation}
and
\begin{equation}
    F(z) \to \frac{1}{z-1}.
\end{equation}
Reconstructing the worldvolume for the curve \eqref{curve-ext} with $F(z)$ as above, one finds that in the $AdS_2$ it becomes two geodesics, emanating from the $J_1$ and $J_2$ charge insertions and ending at the largest charge $J_3$ insertion point. Reconstructing the map for finite $\eps$, one can trace how the initially smooth worldvolume degenerates into two geodesics, as shown in Fig.~\ref{fig:combined_extremal}:

\begin{figure}[h]
    \centering

    \begin{subfigure}[b]{0.48\textwidth}
        \centering
        \includegraphics[width=\textwidth]{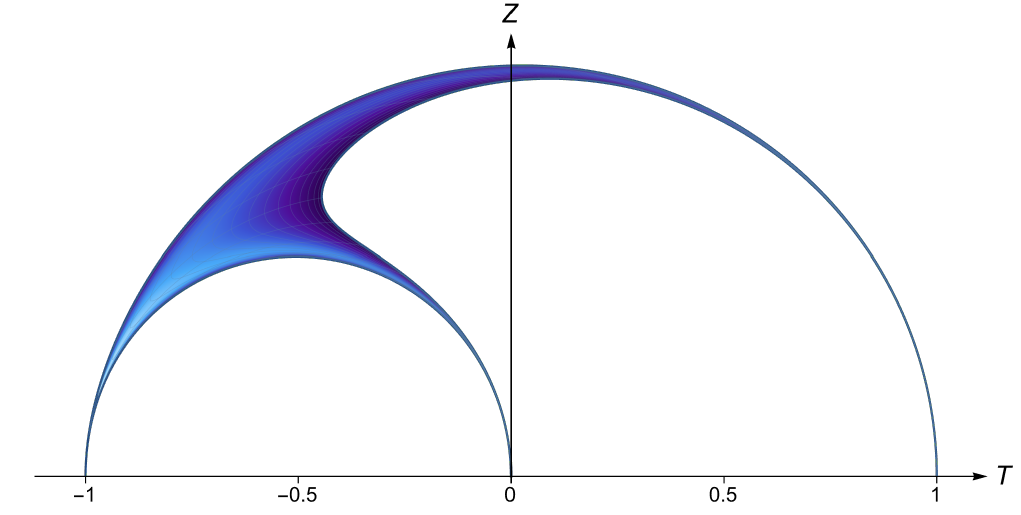}
        \caption{}
        \label{fig:extremal1}
    \end{subfigure}
    \hfill
    \begin{subfigure}[b]{0.48\textwidth}
        \centering
        \includegraphics[width=\textwidth]{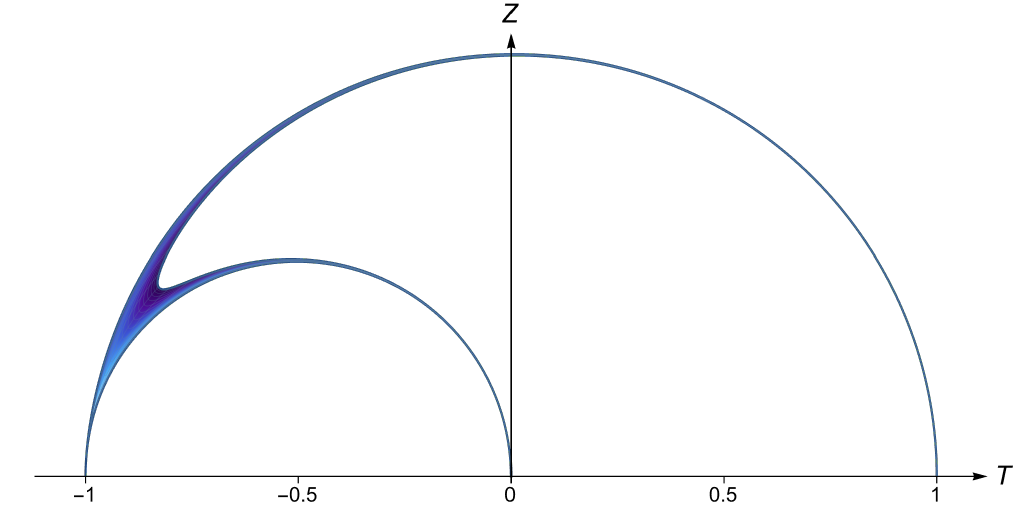}
        \caption{}
        \label{fig:extremal2}
    \end{subfigure}

    \par\vspace{5mm}

    \begin{subfigure}[b]{0.75\textwidth}
        \centering
        \includegraphics[width=\textwidth]{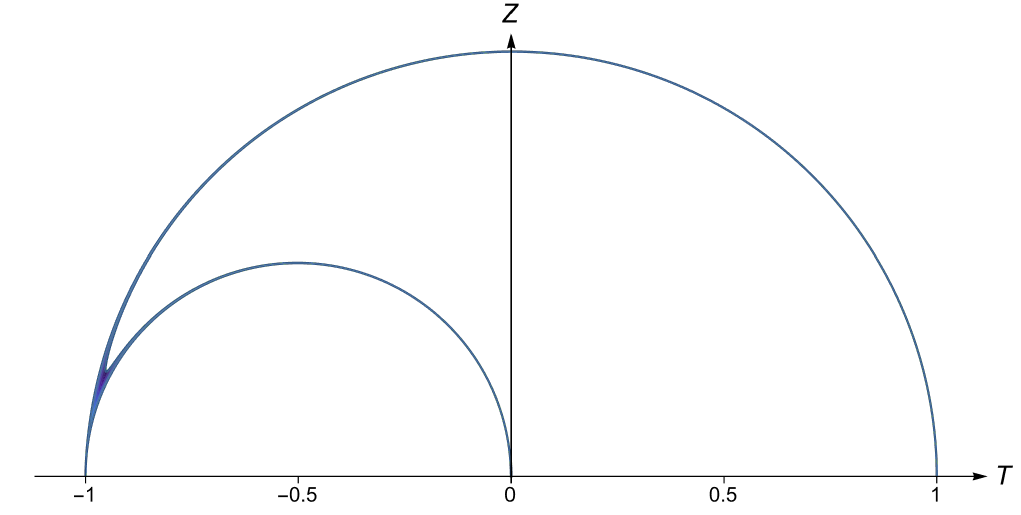}
        \caption{}
        \label{fig:extremal3}
    \end{subfigure}

    \caption{The $AdS_2$ part of the worldvolume of the brane as one approaches extremality, with $j_3 = j_1+j_2-2\epsilon$, the plots are for $\eps = (\frac{1}{100}, \frac{1}{500}, \frac{1}{2000})$ respectively. Taking the extremal limit $\eps \to 0$ one obtains that the worldvolume collapses to two geodesics.}
    \label{fig:combined_extremal}
\end{figure}

The picture we obtain for the extremal worldvolume also agrees with the results for the spinning strings \cite{Klose:2011rm,Minahan:2012fh,Janik:2011bd}, where it was also shown that in the extremal case the AdS worldsheet reduces to geodesics joining at the largest charge insertion point. However, in these papers the extremal structure constant could not be derived from the gravity calculation, whereas for the giant gravitons we can actually access it.

In the limit \eqref{extremal_limit}  one has
\begin{equation}
    \ell_0^2 \sim \frac{j_1 j_2}{4\eps} \to \infty, \qquad k^2 \sim - \ell_0^2,
\end{equation}
i.e. one can see that the extremal limit lies in the exponentially suppressed regime $k^2<0$. Denoting $k = i \kappa$, one has
\begin{equation}
    \ell_0 = \sqrt{\kappa^2+1}, \qquad \ell_1 = \sqrt{\kappa^2 +1-j_1}, \qquad \ell_2 = \sqrt{\kappa^2+1-j_2}, \qquad \ell_3 = -\sqrt{\kappa^2+1-j_3}.
\end{equation}
Plugging this into \eqref{sphere-on-shell-action-final}, expanding for large $\kappa$, and retaining only the exponentially suppressed contribution, one obtains
\begin{equation}
    \frac{1}{N} \log C_{J_1,J_2,J_3}^{\text{gravity, ext}} = \frac{1}{2} \bigg[ (1-j_1) \log (1-j_1) + (1-j_2) \log (1-j_2) - (1-j_3) \log (1-j_3)  \bigg],
\end{equation}
which agrees with the gauge theory result~\eqref{extremal} for the extremal structure constant. This is remarkable since the extremal limit is known to be subtle and the analytic continuation of the correlator need not match the actual answer \cite{DHoker:1999jke}. Strictly speaking the construction of solutions we use fails in the strict extremal limit since extremal correlators preserve a different set of supersymmetries than the non-extremal cases. The relevant supersymmetries in the extremal case agree with those of the instanton solutions studied in \cite{Hashimoto:2000zp, Grisaru:2000zn}.

\section{Conclusions and future directions} \label{sec:Conclusions}

In this paper we proposed a holographic description of the three-point functions of giant graviton operators. Using supersymmetry of the three-point configuration we constructed D3-brane embeddings with a ``pair-of-pants" topology which reach the AdS boundary at three distinct points and extend smoothly into the bulk.
Although solving the equations for the embeddings directly is a non-trivial task, we found that the form of the equations already provides sufficient information to reproduce the three-point functions holographically. Namely, we find that the BPS equations imply that the on-shell D3-brane action localizes to a sum of contributions from the boundaries and one topological contribution, and that the embeddings are holomorphic. The latter fact turns out to be restrictive enough to enable us to find explicit closed forms of the embeddings (which are given in Figures \ref{fig:nonequal_charges}, \ref{fig:3pt-surface}, and \ref{fig:combined_extremal}), and the former enables us to calculate the on-shell actions of these configurations. In this calculation it is crucial that the D3-brane action is supplemented with the additional boundary terms, which fix the Neumann boundary conditions for the branes near the insertion points. These boundary terms are needed for the variational problem to be well defined; the necessity of these boundary terms have been argued in \cite{Bak:2011yy} and more recently in \cite{Yang:2021kot, Holguin:2025dei,Anempodistov:2026dhi}. Evaluating the on-shell action with the boundary terms we reproduce both the coordinate dependence of the three-point functions and the large-$N$ asymptotics of the structure constants  for  fully symmetric as well as for fully anti-symmetric characters. It would be important to determine the precise dictionary at subleading orders of the $1/N$ expansion, where the effects of holographic renormalization are expected to be important \cite{Karch:2005ms,Chen:2026nbd}, and to reproduce the one-loop factors known from the matrix~model side of duality (see~\ref{app:actionA}). In general, an important next goal arising in this respect is the quantization of giant configurations with multiple asymptotic regions, at least in the semi-classical approximation.  

There is a one important point left to clarify: in Sec.~\ref{sec:matrix-results}
we have shown that the structure constant of the sphere giant gravitons contains two windows depending on the external charges: oscillating and exponentially damped. From the supergravity side, we are able to precisely reproduce the result in the oscillatory regime, but to reproduce the exponentially decaying behavior outside the oscillatory regime one needs to understand the selection rules for the saddles. We argued that the Kontsevich-Segal-Witten complex metrics criterion cannot rule out the saddles. So far it is not clear to us how to derive the correct selection rule from the D3-brane path integral, although on the SYM side the choice of the decaying exponent in~\eqref{antisym-exp} is clear: it stems from the cancellations of sign-changing terms.

In our construction supersymmetry played an essential role and there is a good reason to believe that similar techniques should be applicable for computations of more general BPS observables~\cite{Gutowski:1999iu,Hackett-Jones:2004hay,Martucci:2005ht,Martucci:2007ey,Drukker:2022kuz}. A natural target would be to consider generalized calibrations for the holographic duals of the chiral algebra subsector of 4d $
\mathcal{N}=2$ and 6d $(2,0)$ SCFTs \cite{Beem:2013sza, Beem:2014kka}. 
It would be interesting to see whether the same arguments apply for  other types of BPS observables, such as  correlators for huge operators involving bubbling LLM geometries \cite{Lin:2004nb} particularly the ones studied in \cite{Anempodistov:2026trc}, or even for less supersymmetric ones, such as~\cite{Donos:2005vm,Donos:2006iy}. It is also natural to ask whether the same reduction to the topological data can be obtained using the framework of equivariant localization, but we leave these questions for future investigation.

\section*{ Acknowledgments}
We would like to thank Harish Murali and Pedro Vieira for the initial collaboration on this project. We are grateful to Francesco Aprile, Costas Bachas, Raphaël Dulac, Romuald Janik, Shota Komatsu, Oleg Lunin, Juan Maldacena, Tristan McLoughlin, Jesse van Muiden, Lev Senchukov and Bogdan Stefański for fruitful discussions.
We also thank Francesco Aprile, Romuald Janik, Shota Komatsu, Pedro Vieira, and Konstantin Zarembo for their valuable comments on the initial draft of the manuscript.
P.A. would like to also thank Francesco Aprile for the hospitality at the Universidad Complutense de Madrid, where part of this work was completed, and acknowledges financial support for the visit from the EU-funded Marie Sklodowska-Curie Staff Exchanges project HeI (\href{https://cordis.europa.eu/project/id/101182937}{DOI: 10.3030/101182937}). The work of A.H. was supported by ERC-2022-CoG - FAIM 101088193 and by Institut Philippe Meyer at Ecole Normale Sup\'erieure in Paris. A.H.  and V.K. thank the Perimeter Institute for Theoretical Physics, where a part of this work was done, for kind hospitality. 

\section*{AI use disclaimer}
The authors acknowledge the use of Generative Artificial Intelligence as an auxiliary tool during the preparation of this work. The authors accessed commercial models for assistance with technical aspects of the work, for creation of figures and appendices, and for proofreading of the manuscript. All AI-assisted outputs were critically reviewed and checked by the authors, who take full responsibility for the scientific content of this work. V.K. acknowledges OpenAI for  providing the ChatGPT for Academic Researchers.

\newpage
\begin{appendices}
    \setcounter{equation}{0}

\section{Derivation of the large-\texorpdfstring{$N$}{N} asymptotics}
\label{app:C123}

In this appendix, we derive the large-$N$ asymptotics and fluctuation
prefactors of the finite-$N$ structure constants discussed in
Section~\ref{sec:matrix-results}. The antisymmetric result is written in
\eqref{eq:matrix-exact}, and the symmetric counterpart follows by
transposition of the Young diagrams, with the normalization convention
specified below. The exact correlators were obtained in~\cite{Abajian:2023jye}.
The subscripts and superscripts $\mathrm S$ and $\mathrm A$ denote
symmetric and antisymmetric representations, respectively.

We use the variables $j_a=J_a/N$, $b_a=(j_b+j_c-j_a)/2$,
and $s=\sum_a b_a$.
Throughout, $Nb_a$ are nonnegative integers. Interior asymptotics
means fixed $b_a>0$, and $j_a<1$ for antisymmetric representations,
away from coalescing saddles. 
We set
\begin{equation}
 P=b_1b_2b_3,\qquad Q=b_1b_2+b_1b_3+b_2b_3,\qquad \ell_0=\frac{Q}{2\sqrt P} .
\end{equation}
then
\begin{equation}
 \begin{gathered}
 s=\sum_{a=1}^3 b_a=\frac{j_1+j_2+j_3}{2},\\
 \Pi_{\mathrm S}=\prod_a(1+j_a),\quad
 \Pi_{\mathrm A}=\prod_a(1-j_a),\\
 d_{\mathrm S}=Q^2+4P,\qquad d_{\mathrm A}=Q^2-4P.
 \end{gathered}
 \label{app:definitions}
\end{equation}

\subsection*{Finite-\texorpdfstring{$N$}{N} normalization}
\label{app:normalization}
The calculation uses  $U(N)$ Schur operators, with 
$Z_2^{\mathrm S}(J)=(N)_J$ and
$Z_2^{\mathrm A}(J)=N!/(N-J)!$ , and positive square roots for
the two-point normalization. We write $B_N^{\mathrm S}\equiv B_N$.
The symmetric counterpart of the finite-$N$ result
\eqref{eq:matrix-exact} can be written as a terminating hypergeometric series:
\begin{equation}
 C_N^{\mathrm S}=
 \frac{(N)_{Ns}}{\sqrt{\prod_a(N)_{Nj_a}}}
 \sum_{n=0}^{N\min_a b_a}
 \frac{\prod_a(-Nb_a)_n}{(1-N(1+s))_n(n!)^2}.
 \label{app:exactS}
\end{equation}

At fixed integer charges, transposition relates the symmetric and antisymmetric correlators:
\[
 Z_3^{\mathrm A}(N;\boldsymbol J)=(-1)^{Ns}Z_3^{\mathrm S}(-N;\boldsymbol J),
 \qquad Z_2^{\mathrm A}(N;J)=(-1)^J Z_2^{\mathrm S}(-N;J).
\]
Here  $Ns=(J_1+J_2+J_3)/2$ is an integer. Dividing by the positive
two-point normalization gives the structure constant \eqref{app:exactA}. This specifies the
sign convention for the simultaneous continuation
$(N,\boldsymbol j)\mapsto(-N,-\boldsymbol j)$.

\subsection*{Symmetric saddle and its fluctuations}
\label{app:symmetric}
Stirling's formula gives the normalization in front of the sum in \eqref{app:exactS} as
\begin{equation}
 B_N^{\mathrm S}=
 (1+s)^{-1/2}\Pi_{\mathrm S}^{1/4}
 e^{N\Phi_{\mathrm S}}[1+O(N^{-1})],\qquad
 \Phi_{\mathrm S}=(1+s)\log (1+s)
 -\frac12\sum_a(1+j_a)\log(1+j_a).
\end{equation}
Define the symmetric summand by
\[
 T_n^{\mathrm S}=\frac{\prod_a(-Nb_a)_n}
 {(1-N(1+s))_n(n!)^2},\qquad
 C_N^{\mathrm S}=B_N^{\mathrm S}
 \sum_{n=0}^{N\min_a b_a}T_n^{\mathrm S}.
\]
Here $n$ is the integer summation index. For $n=Nt$, the 
Stirling expansion yields
\begin{align}
 T_{Nt}^{\mathrm S}&=\frac{e^{Nf_{\mathrm S}(t)}}{2\pi Nt}
 \sqrt{\frac{P(1+s)}
 {(1+s-t)\prod_a(b_a-t)}}[1+O(N^{-1})],\\
 f_{\mathrm S}(t)&=\sum_a[b_a\log b_a-(b_a-t)\log(b_a-t)]
 -(1+s)\log (1+s)
 +(1+s-t)\log(1+s-t)-2t\log t.
\end{align}
The terms are positive. The ratio of consecutive terms tends to one
at the saddle point, or equivalently
$f_{\mathrm S}'(t)=0$, which gives
\begin{equation}
 \prod_a(b_a-t)=t^2(1+s-t),\qquad
 t^2+Qt-P=0,\qquad
 t_{\mathrm S}=\frac{\sqrt{d_{\mathrm S}}-Q}{2}.
 \label{app:saddleS}
\end{equation}
The cubic terms cancel since $s=\sum_a b_a$.
The unique saddle lies in $0<t_{\mathrm S}<\min_a b_a$, with
\begin{equation}
 f_{\mathrm S}''(t)=-\sum_a\frac1{b_a-t}
 +\frac1{1+s-t}-\frac2t,\qquad
 f_{\mathrm S}''(t_{\mathrm S})
 =-\frac{\sqrt{d_{\mathrm S}}}{t_{\mathrm S}^2(1+s-t_{\mathrm S})}.
\end{equation}
Replacing the sum by $N\int dt$ and performing its Gaussian integral
therefore gives
\begin{align}
 C_N^{\mathrm S}&=
 \frac{\mathcal P_{\mathrm S}}{\sqrt N}
 e^{N\mathcal S_{\mathrm S}}[1+O(N^{-1})],\\
 \mathcal P_{\mathrm S}&=
 \frac{\Pi_{\mathrm S}^{1/4}\sqrt P}
 {\sqrt{2\pi}\,t_{\mathrm S}\sqrt{1+s-t_{\mathrm S}}
 d_{\mathrm S}^{1/4}},\label{app:prefactorS}\\
 \mathcal S_{\mathrm S}&=-\frac12\sum_a(1+j_a)\log(1+j_a)
 +\sum_a b_a\log\frac{b_a}{b_a-t_{\mathrm S}}
 +(1+s)\log(1+s-t_{\mathrm S}).
 \label{app:actionS}
\end{align}
Using \eqref{eq:matrix-ell}, one has
$t_{\mathrm S}=\sqrt{b_1b_2b_3} \left(\sqrt{1+\ell_0^2}-\ell_0\right)$. Substitution in \eqref{app:actionS},
with $\operatorname{arctanh}x=\frac12\log[(1+x)/(1-x)]$,
gives exactly the real hyperbolic action in
\eqref{eq:matrix-symmetric}.

\subsection*{Antisymmetric sum and the contributing saddles}
\label{app:antisymmetric}
Transposing the three Young diagrams gives instead of \eqref{app:exactS} the finite alternating sum
\begin{equation}
 Z_3^{\mathrm A}=N!\prod_a(Nb_a)!
 \sum_{n=\max(0,-N(1-s))}^{N\min_a b_a}
 \frac{(-1)^n}
 {(N(1-s)+n)!(n!)^2\prod_a(Nb_a-n)!},
 \qquad
 C_N^{\mathrm A}=\frac{Z_3^{\mathrm A}}{\sqrt{\prod_a Z_2^{\mathrm A}(J_a)}}.
 \label{app:exactA}
\end{equation}
This form is regular also at $s\geq1$, where a separated
Pochhammer prefactor and hypergeometric function can be singular.
For $s<1$, write the normalized structure constant as
\[
 C_N^{\mathrm A}=B_N^{\mathrm A}
 \sum_{n=0}^{N\min_a b_a}T_n^{\mathrm A}.
\]
Here $n$ is the integer summation index and $T_n^{\mathrm A}$ is the
$n$-th term of the terminating hypergeometric series, excluding the
normalization factor $B_N^{\mathrm A}$. Explicitly,
\begin{equation}
 B_N^{\mathrm A}=\frac{N!/(N(1-s))!}
 {\sqrt{\prod_a Z_2^{\mathrm A}(J_a)}},\qquad
 T_n^{\mathrm A}=\frac{\prod_a(-Nb_a)_n}
 {(1+N(1-s))_n(n!)^2}.
\end{equation}
The Stirling exponent of $B_N^{\mathrm A}$ is
$\Phi_{\mathrm A}=-(1-s)\log (1-s)
+\frac12\sum_a(1-j_a)\log(1-j_a)$, with prefactor
$(1-s)^{-1/2}\Pi_{\mathrm A}^{1/4}$.
An analytic branch of the summand exponent is
\begin{align}
 f_{\mathrm A}(t)={}&\sum_a[b_a\log b_a-(b_a-t)\log(b_a-t)]
 +(1-s)\log (1-s)\notag\\
 &-(1-s+t)\log(1-s+t)-2t\log t-i\pi t.
\end{align}
The phase $e^{-i\pi Nt}=(-1)^n$ must be retained. The continued
stationary equation is
\begin{equation}
 \prod_a(b_a-t)=-t^2(1-s+t),\qquad
 t^2-Qt+P=0,\qquad t_\pm=\frac{Q\pm\sqrt{d_{\mathrm A}}}{2}.
 \label{app:saddleA}
\end{equation}
Taking absolute values in the series before performing the saddle approximation
would give a different equation and lose the cancellations.

To analyze two different regimes, the exponential and the oscillating one, it is convenient to rewrite the finite sum \eqref{app:exactA} as the exact double contour
integral 
\begin{equation}
 Z_3^{\mathrm A}=\frac{N!(Nb_3)!}{[N(1-j_3)]!}
 \frac1{(2\pi i)^2}
 \oint_{\mathcal C_z}\frac{dz}{z}
 \oint_{\mathcal C_w}\frac{dw}{w}\,
 \frac{(1+z)^{N(1-j_3)}(1+w)^{Nb_1}(w-z)^{Nb_2}}
 {z^{Nb_3}w^{Nb_2}}.
 \label{app:contour}
\end{equation}
Each contour is initially a small circle enclosing the origin once
counterclockwise. All powers are integers, so the original integrand
is single-valued. Expanding the numerator and evaluating the two
residues reproduces \eqref{app:exactA}.
For the saddle-point analysis, write the integrand as
$(dz/z)(dw/w)e^{NF(z,w)}$, with
\begin{equation}
 F=(1-j_3)\log(1+z)+b_1\log(1+w)+b_2\log(w-z)
 -b_3\log z-b_2\log w.
\end{equation}
The stationary equations $\partial_zF=\partial_wF=0$ give
$w=t/(b_1-t)$, $z=(b_3-t)/(1-s+t)$ where \(t\) 
is defined in  \eqref{app:saddleA}. Locally near a nonzero saddle, introduce
$u=\log z$ and $v=\log w$. This makes the measure flat:
$(dz/z)(dw/w)=du\,dv$. Consequently the Gaussian factor involves
the Hessian $H$ of $F(e^u,e^v)$ with respect to $(u,v)$, evaluated
at the saddle. Its determinant is
\begin{equation}
 \det H=\frac{t^2(1-s+t)(Q-2t)}{b_1b_2(1-j_3)}.
\end{equation}

Writing $F_*=F(z_*,w_*)$ for the phase evaluated at the saddle,
the Gaussian integral about this saddle contributes
$e^{NF_*}/(2\pi N\sqrt{\det H})$.
The normalized factorial factor multiplying the double integral in
\eqref{app:contour} has Stirling prefactor
$\sqrt{2\pi N}\sqrt{b_3/(1-j_3)}\Pi_{\mathrm A}^{1/4}$ and exponent
\[
 \Phi_0=b_3\log b_3-(1-j_3)\log(1-j_3)
       +\frac12\sum_a(1-j_a)\log(1-j_a).
\]
Combining this with the Gaussian integral gives
$\mathcal S_{\mathrm A}=\Phi_0+F_*$ (up to phases whose exponentials
are unity on the integer charge lattice) and the following
permutation-symmetric expressions:
\begin{align}
 \mathcal S_{\mathrm A}(t)&=
 \frac12\sum_a(1-j_a)\log(1-j_a)
 +\sum_a b_a\log\frac{b_a}{b_a-t}
 -(1-s)\log(1-s+t),\label{app:actionA}\\
 \mathcal P_{\mathrm A}(t)&=
 \frac{\Pi_{\mathrm A}^{1/4}\sqrt P}
 {\sqrt{2\pi}\sqrt{t^2(1-s+t)(Q-2t)}}.
 \label{app:prefactorA}
\end{align}
For a complex saddle the logarithms are principal, and the denominator
in \eqref{app:prefactorA} is one principal square root of the entire
product. Splitting it into several principal roots can change the phase.

\paragraph{Real saddles, $d_{\mathrm A}>0$.}
The logarithmic Hessian evaluated at a real saddle $t$ has determinant
\[
 \det H(t)=\frac{t^2(1-s+t)(Q-2t)}{b_1b_2(1-j_3)}.
\]
The two roots are $t_\pm=(Q\pm\sqrt{d_{\mathrm A}})/2$,
so $Q-2t_\pm=\mp\sqrt{d_{\mathrm A}}$.
The denominator is positive in the physical interior. Moreover,
\[
 (1-s+t_-)(1-s+t_+)=\Pi_{\mathrm A}>0,
\]
so the two factors $1-s+t_\pm$ have the same sign.
There are therefore exactly two possibilities:
\begin{itemize}
 \item If $1-s+t_\pm>0$, then
 $\det H(t_-)>0$ and $\det H(t_+)<0$: select $t_-$.
 Equivalently, this part of the real-saddle domain is characterized by
 $2(1-s)+Q>0$. It reaches the extremal faces, for example
 $b_3=0$, or $j_3=j_1+j_2<1$, and their permutations.
 Near such a face, $b_3$ is small and positive while $j_1,j_2$
 are fixed with $j_1+j_2<1$; on the face itself,
 $1-s=1-j_3>0$ and $d_{\mathrm A}=(b_1b_2)^2>0$.
 The face is a boundary limit; the present saddle formula applies
 in the adjacent physical interior.
 \item If $1-s+t_\pm<0$, then
 $\det H(t_+)>0$ and $\det H(t_-)<0$: select $t_+$.
 Equivalently, this part of the real-saddle domain is characterized by
 $2(1-s)+Q<0$. It reaches the corner $j_1=j_2=j_3=1$,
 where all three antisymmetric representations have column length $N$.
 In its interior, all three $j_a$ are close to, but smaller than, one.
 At the corner, $b_a=1/2$, $s=3/2$, $Q=3/4$,
 and $d_{\mathrm A}=1/16$, so $2(1-s)+Q=-1/4$;
 these strict sign conditions persist in a neighborhood inside
 the physical domain. The corner itself is again only a boundary limit.
\end{itemize}
The positive-determinant root is thus specified compactly by
\begin{equation}
 (1-s+t_*)(Q-2t_*)>0.
 \label{app:selection}
\end{equation}
To relate this sign test to Gaussian decay, write
$z=z_*e^{i\theta}$ and $w=w_*e^{i\psi}$. Locally,
\[
 F(z_*e^{i\theta},w_*e^{i\psi})
 =F_*-\frac12(\theta,\psi)H
       \begin{pmatrix}\theta\\\psi\end{pmatrix}
       +O\bigl((|\theta|+|\psi|)^3\bigr).
\]
At the selected root the other principal-minor condition is also
satisfied: $H_{vv}=2t_*-t_*^2(1/b_1+1/b_2)>0$, where $v=\log w$.
Hence $H$ is positive definite and both angular directions give
Gaussian decay. The other root has $\det H<0$ and one growing
angular direction. This is a local stability test; identifying the contributing
saddle also requires following the original contours.
The change of regimes is analogous to that of the Airy function:
on one side, a single contributing saddle gives exponential decay;
on the other, two conjugate saddles interfere to produce oscillations.

The contributing real saddle need not lie in the original summation
interval. Define its real decay rate by
\[
 \mathcal S_{\mathrm A}^{\mathrm R}
 :=\operatorname{Re}\mathcal S_{\mathrm A}(t_*).
\]
This is the exponential rate of the magnitude of the structure constant;
the argument-dependent $\mathcal S_{\mathrm A}(t)$ in
\eqref{app:actionA} is the complex saddle action. Thus
\begin{align}
 C_N^{\mathrm A}&=\varepsilon_N
 \frac{\mathcal P_{\mathrm A}^{\mathrm R}}{\sqrt N}
 e^{N\mathcal S_{\mathrm A}^{\mathrm R}}
 [1+O(N^{-1})],\label{app:realA}\\
 \mathcal P_{\mathrm A}^{\mathrm R}&=
 \frac{\Pi_{\mathrm A}^{1/4}\sqrt P}
 {\sqrt{2\pi}\,t_*\sqrt{|1-s+t_*|}\,d_{\mathrm A}^{1/4}},\qquad
 \varepsilon_N=(-1)^{E_N},\\
 E_N&=\sum_a Nb_a\,\Theta(t_*-b_a)
       -N(1-s)\,\Theta(s-1-t_*).
\end{align}
Here $\Theta$ is the Heaviside step function. $E_N$ is an integer.
The real part of \eqref{app:actionA} uses absolute-value logarithms
and is negative, giving exponential suppression in the regime $\ell_0>1$.

\paragraph{Conjugate saddles, $d_{\mathrm A}<0$.}
\label{app:oscillatory}
Choose $t_-=(Q-i\sqrt{-d_{\mathrm A}})/2$.
The identities
\begin{equation}
 |b_a-t_-|^2=b_a^2(1-j_a),\qquad
 |1-s+t_-|^2=\Pi_{\mathrm A}
\end{equation}
show that $\operatorname{Re}\mathcal S_{\mathrm A}(t_-)=0$.
Moreover $t_-=\sqrt P(\ell_0-ik)$, with
$k=\sqrt{1-\ell_0^2}$. Define
$\Theta:=\operatorname{Im}\mathcal S_{\mathrm A}(t_-)$, using the
principal-logarithm convention of \eqref{app:actionA}. The conjugate
actions are $\pm i\Theta$, corresponding to the two branches in
\eqref{eq:matrix-antisymmetric-action}, with phases understood on the
integer charge lattice. Both conjugate contributions must be retained:
\begin{align}
 C_N^{\mathrm A}&=\frac2{\sqrt N}
 \operatorname{Re}\!\left[\mathcal P_{\mathrm A}(t_-)e^{iN\Theta}\right]
 +O(N^{-3/2})\notag\\
 &=\sqrt{\frac2{\pi N}}(-d_{\mathrm A})^{-1/4}
 \cos(N\Theta+\varphi)+O(N^{-3/2}),\qquad
 \varphi=\arg\mathcal P_{\mathrm A}(t_-).
 \label{app:oscillation}
\end{align}
Restoring the fluctuation factors in the leading interference pattern
\eqref{eq:matrix-interference} gives the real amplitude and phase
\[
 a_0(\boldsymbol j)=|\mathcal P_{\mathrm A}(t_-)|
 =\frac{(-d_{\mathrm A})^{-1/4}}{\sqrt{2\pi}},\qquad
 \varphi(\boldsymbol j)=\arg\mathcal P_{\mathrm A}(t_-).
\]
The error is additive, including near oscillatory zeros.

\subsection*{Coalescence and the extremal case}
\label{app:boundaries}
At $d_{\mathrm A}=0$, set $t_0=Q/2$. The second derivative vanishes,
whereas $f_{\mathrm A}'''(t_0)=-2/[t_0^2(1-s+t_0)]$.
Replacing the degenerate Gaussian by its cubic integral yields
\begin{equation}
 C_N^{\mathrm A}=\varepsilon_N
 \frac{\Pi_{\mathrm A}^{1/4}\sqrt P}
 {[t_0^2|1-s+t_0|]^{2/3}}
 \operatorname{Ai}(0)N^{-1/3}[1+O(N^{-1/3})],\qquad
 \operatorname{Ai}(0)=\frac1{3^{2/3}\Gamma(2/3)}.
\end{equation}
The sign is the limit from the adjoining real-saddle region.
Balancing the cubic term with the displacement from the coalescence
surface gives a transverse layer of width $O(N^{-2/3})$; the displayed
formula is its value on the surface, not a uniform crossover formula.

On the extremal face $b_1=0$, or $j_1=j_2+j_3$, the series is one
and the exact normalized result in either representation is
\begin{equation}
C_{N,\mathrm{ext}}^{\mathrm{S,A}}
=\sqrt{\frac{Z_2^{\mathrm{S,A}}(Nj_1)}
 {Z_2^{\mathrm{S,A}}(Nj_2)Z_2^{\mathrm{S,A}}(Nj_3)}}.
\end{equation}
Stirling's formula directly gives, for $j_1<1$ in the antisymmetric case,
\begin{align}\label{extremal}
C_{N,\mathrm{ext}}^{\mathrm{S,A}}&=
 \left[\frac{(1\pm j_2)(1\pm j_3)}{1\pm j_1}\right]^{1/4}
 e^{N\mathcal S_{\mathrm{S,A},\mathrm{ext}}}[1+O(N^{-1})],\notag\\
 \mathcal S_{\mathrm{S,A},\mathrm{ext}}&=
 \pm\frac12\left[(1\pm j_1)\log(1\pm j_1)
 -\sum_{a=2}^3(1\pm j_a)\log(1\pm j_a)\right].
\end{align}
The upper and lower signs denote symmetric and antisymmetric operators.
For the lower sign, the identity
$\log(1-j)=-2\operatorname{arctanh}[j/(2-j)]$ rewrites the extremal
action in real hyperbolic form. There is no $N^{-1/2}$ on this face
because no interior Gaussian sum remains. Maximal-column
boundaries require separate limits of \eqref{app:exactA}.

\subsection*{Numerical checks}
\label{app:numerics}
The following small sample compares the exact normalized sums with
the leading saddle result including its Gaussian prefactor (and phase).
For $(j_1,j_2,j_3)=(0.4,0.6,0.8)$, namely
$(b_1,b_2,b_3)=(0.5,0.3,0.1)$, the symmetric action is
$\mathcal S_{\mathrm S}=0.2150831314$. At $N=800$, the exact value is
$N^{-1}\log C_N^{\mathrm S}\simeq 0.2115360336$, compared with the
saddle approximation (including prefactor) $0.2115373921$.
For the antisymmetric operators with the same charges (the oscillatory
regime), the exact structure constant is
$C_N^{\mathrm A}\simeq-0.0892183486$, compared with the saddle
approximation $-0.0896187531$.

For $(j_1,j_2,j_3)=(0.5,0.21,0.31)$, or
$(b_1,b_2,b_3)=(0.01,0.30,0.20)$, there is a real saddle with action
$\mathcal S_{\mathrm A}^{\mathrm R}=-0.01135788362$.
At $N=800$, the exact logarithmic quantity is
$N^{-1}\log C_N^{\mathrm A}\simeq -0.0137172467$, compared with the saddle
approximation (including the prefactor) $-0.0137032905$.

At $N=800$, the relative errors $|C_{N,\mathrm{saddle}}/C_N-1|$
are approximately $0.109\%$ for the symmetric example, $0.449\%$ for
the oscillatory antisymmetric example, and $1.123\%$ for the real-saddle
antisymmetric example.
For numerical stability, the finite sums were evaluated with exact
rational arithmetic before applying the two-point normalization at
60 and 100 decimal digits. The symmetric sum was also checked by its
term recurrence, and the antisymmetric sum by independent coefficient
extraction from \eqref{app:contour}. The complex saddle was evaluated
in double precision. 

These comparisons test the prefactors
as well as the exponential actions.

\section{Spin connection and derivation of the Killing spinor} \label{app:spin-connection}

The forms $\tau_i$ satisfy the following Maurer-Cartan equations:
\begin{equation}
    \begin{aligned}
        d\tau_1+ \tau_2\wedge \tau_3&=0,\\
          d\tau_2+ \tau_3\wedge \tau_1&=0,\\
            d\tau_3+ \tau_1\wedge \tau_2&=0.
    \end{aligned}
\end{equation}
These imply the following relations for the hatted frame forms:
\begin{equation}
    \begin{aligned}
       d \hat{\vartheta}^{h_1}+ \tau_1\wedge \hat{\vartheta}^{h_2}&=0,
       \\   
         d \hat{\vartheta}^{h_2}-\tau_1\wedge\hat{\vartheta}^{h_1} &=0,\\
         d\hat{\vartheta}^{r_1}+ (\cos\psi\, \tau_1+ \sin\psi\,\tau_2 )\wedge \hat{\vartheta}^{r_2}&=0,\\
          d\hat{\vartheta}^{r_2}+ \tau_1\wedge \tau_2= d\hat{\vartheta}^{r_2}- (\cos\psi\, \tau_1+ \sin\psi\,\tau_2 )\wedge \hat{\vartheta}^{r_1}&=0.
    \end{aligned}
\end{equation}
From these conditions we can read-off the components of the spin connections and curvature forms $\hat{\Omega}= d\hat{\omega}+ \omega\wedge \omega$:
\begin{equation}
\begin{aligned}
 \hat{\omega}^{h_1 h_2}&=\tau_1=\csc \psi\,\hat{\vartheta}^{r_1}  -i \cot \psi \hat{\vartheta}^{h_1}, \\
 \hat{\omega}^{r_1 r_2}&=\cos\psi\, \tau_1+ \sin\psi\,\tau_2 =\cot \psi\,\hat{\vartheta}^{r_1}  -i \csc \psi \hat{\vartheta}^{h_1},\\
 \hat{\Omega}^{h_1 h_2}&=d\tau_1+ (\omega\wedge \omega)^{h_1h_2}=-\tau_2\wedge\tau_3= -\hat{\vartheta}^{h_1}\wedge \hat{\vartheta}^{h_2},\\
 \hat{\Omega}^{r_1 r_2}&=\hat{\vartheta}^{r_1}\wedge \hat{\vartheta}^{r_2}.
\end{aligned}
\end{equation}
Because we are working in Euclidean signature we can raise and lower the indices without having to worry about signs.

The torsion free connection is defined by the Cartan equations
\begin{equation}
    d \vartheta^A+ \omega^A_{\;\;B} \wedge \vartheta^B=0.
\end{equation}

Explicitly, the equations for the spin connection are 
\begin{equation}
\begin{aligned}
    d \vartheta^u+ \omega^u_B\wedge \vartheta^B&=
   \omega^u_B\wedge \vartheta^B=0,\\
     d \vartheta^{h_p}+ \omega^{h_p}_B\wedge \vartheta^B&= -\tanh u\, \vartheta^{h_p}\wedge \vartheta^{u}- \hat{\omega}^{h_p}_{h_q}\wedge \vartheta^{h_q}+\omega^{h_p}_B \wedge \vartheta^B=0,\\
     d \vartheta^{X_p}+ \omega^{X_p}_B\wedge \vartheta^B&= -\coth u\,\vartheta^{X_p}\wedge \vartheta^{u}- \hat{\omega}^{X_p}_{X_q}\wedge \vartheta^{X_q}+\omega^{X_p}_B \wedge \vartheta^B=0.
\end{aligned}
\end{equation}
and
\begin{equation}
\begin{aligned}
    d \vartheta^v+ \omega^v_B\wedge \vartheta^B&=
    \omega^v_B\wedge \vartheta^B=0,\\
     d \vartheta^{r_p}+ \omega^{r_p}_B\wedge \vartheta^B&= \tan v\, \vartheta^{r_p}\wedge \vartheta^{v}- \hat{\omega}^{r_p}_{r_q}\wedge \vartheta^{r_q}+\omega^{r_p}_B \wedge \vartheta^B=0,\\
     d \vartheta^{Y_p}+ \omega^{Y_p}_B\wedge \vartheta^B&= -\cot v\,\vartheta^{Y_p}\wedge \vartheta^{v}- \hat{\omega}^{Y_p}_{Y_q}\wedge \vartheta^{Y_q}+\omega^{Y_p}_B \wedge \vartheta^B=0.
\end{aligned}
\end{equation}
The solutions to these equations are 
\begin{equation}
\begin{aligned}
    \omega^{h_p}_{\,\,\,\, \,\,h_q}&= \hat {\omega}^{h_p}_{\,\,\,\,\,\, h_q}, \qquad \omega^{h_p}_{\,\,\,\,\,u}= \tanh u \, \vartheta^{h_p}=\sinh u\, \hat{\vartheta}^{h_p},\\   \omega^{X_p}_{\,\,\,\, \,\,X_q}&= \hat {\omega}^{X_p}_{\,\,\,\,\,\, X_q}, \qquad \omega^{X_p}_{\,\,\,\,\,u}= \, \coth u\,\vartheta^{X_p}= \cosh u\, \hat{\vartheta}^{X_p},\\
    \omega^{r_p}_{\,\,\,\, \,\,r_q}&= \hat {\omega}^{r_p}_{\,\,\,\,\,\, r_q}, \qquad \omega^{r_p}_{\,\,\,\,\,v}= -\tan v \, \vartheta^{r_p},\\   \omega^{Y_p}_{\,\,\,\, \,\,Y_q}&= \hat {\omega}^{Y_p}_{\,\,\,\,\,\, Y_q}, \qquad \omega^{Y_p}_{\,\,\,\,\,v}= \cot v\, \vartheta^{Y_p}.
\end{aligned}
\end{equation}

The remaining $S^2_X$ and $S^2_{Y}$ components are the usual frame and spin connections for unit spheres:
\begin{equation}
\begin{aligned}
      \hat{\vartheta}^{X_1}&= d\alpha_1, \qquad   \hat{\vartheta}^{X_2}= \cos \alpha_1 d\alpha_2,\\
        \hat{\vartheta}^{Y_1}&= d\beta_1, \qquad   \hat{\vartheta}^{Y_2}= \cos \beta_1 d\beta_2,\\
         \omega^{X_1}_{\,\,\,\, \,\,X_2}&= \tan \alpha_1 \hat{\theta}^{X_2}, \qquad     \omega^{Y_1}_{\,\,\,\, \,\,Y_2}=  \tan \beta_1 \hat{\theta}^{Y_2}.
\end{aligned}
\end{equation}
Putting everything together the non-zero components of the spin connection are:
\begin{equation}
\begin{aligned}
 \omega^{u h_1}
 &= -i\sinh u\,\tau_2,
&
 \omega^{u h_2}
 &= i\sinh u\,\tau_3,
\\
 \omega^{vr_1}
 &=\sin v\sin\psi\,\tau_1
   -\sin v\cos\psi\,\tau_2,
&
 \omega^{vr_2}
 &=\sin v\,d\psi+\sin v\,\tau_3,
\\
 \omega^{r_1r_2}
 &=\cos\psi\,\tau_1+\sin\psi\,\tau_2,  & \omega^{h_1h_2}
 &=\tau_1,
\\[1mm]
 \omega^{uX_1}
 &=-\cosh u\,d\alpha_1,
&
 \omega^{uX_2}
 &=-\cosh u\cos\alpha_1\,d\alpha_2,
&
 \omega^{X_1X_2}
 &=\sin\alpha_1\,d\alpha_2,
\\
 \omega^{vY_1}
 &=-\cos v\,d\beta_1,
&
 \omega^{vY_2}
 &=-\cos v\cos\beta_1\,d\beta_2,
&
 \omega^{Y_1Y_2}
 &=\sin\beta_1\,d\beta_2.
\end{aligned}
\end{equation}

\subsection*{Killing Spinor} \label{app:killing-spinor}

Let us derive the Killing spinor in the symmetry-adapted coordinates \eqref{metric-symmetry-adapted}.

The gravitino variation is
\begin{equation}
    \delta \psi_M = \bigg( \nabla_M + \frac{i}{16 \cdot 5!} F_{A_1...A_5} \Gamma^{A_1...A_5} \Gamma_M  \bigg) \eps=0,
\end{equation}
where the spinor $\eps$ is subject to the chirality condition
\begin{equation}
    \Gamma_{11} \equiv \Gamma^{01...9}, \qquad \Gamma_{11}\eps = \eps,
\end{equation}
and the five-form is
\begin{equation}
    F_5 = 4 (\text{vol}(AdS_5)+\text{vol}(S_5)).
\end{equation}
Note that the signs in gravitino variation, the chirality condition and orientation in $F_5$ are intertwined, which is the reason we write the chirality condition with upper indices. 

After the Wick rotation 
\begin{equation}
    t = -i \tau,\qquad \Gamma^0 \to -i \Gamma^0,
\end{equation}
the five-form becomes
\begin{equation}
    F_5 = 4 (-i\text{vol}(EAdS_5)+\text{vol}(S_5)),
\end{equation}
where the volume form $\text{vol}(EAdS_5)$ is ordered as $(u,\tau,\rho,\alpha_1,\alpha_2)$. Plugging this into the Killing spinor equation and using the chirality condition, the equations can be rewritten as follows:
\begin{equation}
    \left(d +\frac{1}{4}\omega^{AB}\Gamma_{AB}+ \frac{1}{2}\mathcal{I} \vartheta^A\Gamma_{A} \right)\epsilon=0.
\end{equation}
where $\mathcal{I} \equiv \Gamma_{u \tau \rho \alpha_1 \alpha_2}$. In components:
\begin{equation}
    \begin{aligned}
        \bigg( \partial_u + \frac{1}{2}  \mI \Gamma_u \bigg) \eps =0,\\
        \bigg( \partial_{\nu} + \frac{1}{2}  \mI \Gamma_{\nu} \bigg) \eps =0,\\
        \bigg( \partial_{\psi} + \frac{1}{2} \sin \nu \Gamma_{\nu r_2} + \frac{1}{2} \cos\nu \mI \Gamma_{r_2} \bigg) \eps=0,\\
        \bigg( \partial_{\alpha_1} - \frac{1}{2} \cosh u \Gamma_{uX_1} + \frac{1}{2} \sinh u \,\mI \Gamma_{X_1}  \bigg) \eps=0,\\
        \bigg( \partial_{\alpha_2} -\frac{1}{2} \cosh u \cos \alpha_1 \Gamma_{uX_2} + \frac{1}{2} \sin \alpha_1 \Gamma_{X_1X_2}+ \frac{1}{2} \sinh u \cos\alpha_1 \mI \Gamma_{X_2}  \bigg) \eps=0,\\
        \bigg( \partial_{\beta_1} - \frac{1}{2} \cos \nu \Gamma_{\nu Y_1} + \frac{1}{2} \sin \nu \mI \Gamma_{Y_1}  \bigg) \eps=0,\\
        \bigg( \partial_{\beta_2} - \frac{1}{2} \cos \nu \cos\beta_1 \Gamma_{\nu Y_2} + \frac{1}{2} \sin\beta_1 \Gamma_{Y_1 Y_2} + \frac{1}{2} \sin\nu \cos\beta_1 \mI \Gamma_{Y_2}  \bigg) \eps=0.
    \end{aligned}
\end{equation}
One has to solve these equations from top to bottom, and using the identities
\begin{equation}
    \begin{aligned}
        e^{-\frac{u}{2} \mI \Gamma_u} = \cosh \frac{u}{2} - \sinh \frac{u}{2} \mI \Gamma_u,\\
        e^{-\frac{v}{2} \mI \Gamma_v} = \cos \frac{v}{2} - \sin \frac{v}{2} \mI \Gamma_v,\\
        e^{\frac{\alpha_1}{2} \Gamma_{uX_1}} = \cos \frac{\alpha_1}{2} + \sin \frac{\alpha_1}{2} \Gamma_{uX_1},
    \end{aligned}
\end{equation}
one obtains
\begin{equation}
    \eps = e^{-\frac{u}{2} \mI \Gamma_u} e^{-\frac{\nu}{2} \mI \Gamma_{\nu} } e^{-\frac{\psi}{2} \mI \Gamma_{r_2}} e^{\frac{\alpha_1}{2} \Gamma_{uX_1}} e^{\frac{\alpha_2}{2} \Gamma_{uX_2}} e^{\frac{\beta_1}{2} \Gamma_{\nu Y_1}} e^{\frac{\beta_2}{2} \Gamma_{\nu Y_2}} U_g \eps_0.
\end{equation}
Now, let's determine the $g$-dependent part $U_g$. The Killing spinor equations in directions $\tau_i$ are
\begin{equation}
    \begin{aligned}
        &\bigg( \mathcal{L}_{\tau_1} + \frac{1}{2} \Gamma_{h_1 h_2} + \frac{1}{2} \sin \nu \sin\psi \Gamma_{\nu r_1} + \frac{1}{2} \cos\psi \Gamma_{r_1 r_2} + \frac{1}{2} \cos\nu \sin\psi \mI \Gamma_{r_1} \bigg) \eps=0,\\
    &\bigg( \mathcal{L}_{\tau_2} - \frac{i}{2} \sinh u \Gamma_{u h_1} - \frac{1}{2} \sin \nu \cos\psi \Gamma_{\nu r_1}+\frac{1}{2} \sin\psi \Gamma_{r_1 r_2} + \frac{i}{2} \cosh u \mI \Gamma_{h_1} - \frac{1}{2} \cos\nu \cos\psi \mI \Gamma_{r_1} \bigg) \eps=0,\\
    &\bigg( \mathcal{L}_{\tau_3} + \frac{i}{2} \sinh u \Gamma_{uh_2} + \frac{1}{2} \sin\nu \Gamma_{\nu r_2} - \frac{i}{2} \cosh u \mI \Gamma_{h_2} + \frac{1}{2} \cos\nu \mI \Gamma_{r_2}   \bigg) \eps=0.
    \end{aligned}
\end{equation}
Commuting exponentials through these expressions, one obtains
\begin{equation}
    \begin{aligned}
        (\mathcal{L}_{\tau_1} + B_1) U_g\eps_0=0,\\
        (\mathcal{L}_{\tau_2} + B_2) U_g\eps_0=0,\\
        (\mathcal{L}_{\tau_3} + B_3) U_g\eps_0=0,
    \end{aligned}
\end{equation}
where $B_i$ are the Clifford representatives of the $SO(3,\mathbb{C})$ generators. They are given by
\begin{equation}
    \begin{aligned}
        B_1 &= \frac{1}{2} (\Gamma_{h_1h_2}+\Gamma_{r_1r_2}),\\
        B_2 &= -\frac{1}{2} \mI (\Gamma_{r_1} - i \Gamma_{h_1}),\\
        B_3 &= \frac{1}{2} \mI (\Gamma_{r_2} - i \Gamma_{h_2}).
    \end{aligned}
\end{equation}
The $B_i$ obey commutation relation $ [B_i,B_j] = \eps_{ijk}B_k $. Introducing the exponential coordinates for the group element $g$ as
\begin{equation}
    g = e^{\chi_i L_i},
\end{equation}
one can write 
\begin{equation}
    U_g = e^{-\chi_i B_i}.
\end{equation}
Then, the full Killing spinor is 
\begin{equation} \label{Killing-spinor-app}
    \eps = e^{-\frac{u}{2} \mI \Gamma_u} e^{-\frac{\nu}{2} \mI \Gamma_{\nu} } e^{-\frac{\psi}{2} \mI \Gamma_{r_2}} e^{\frac{\alpha_1}{2} \Gamma_{uX_1}} e^{\frac{\alpha_2}{2} \Gamma_{uX_2}} e^{\frac{\beta_1}{2} \Gamma_{\nu Y_1}} e^{\frac{\beta_2}{2} \Gamma_{\nu Y_2}} e^{-\chi_i B_i}\eps_0,
\end{equation}
and the two kappa-symmetry projection conditions \eqref{eq:projection-conditions} give following seven equations:
\begin{equation}
\begin{aligned}
\mathcal{P}_{h_1v}
&=
\left(
 i\cot v\,\mathcal{P}_{h_1h_2}
 -\csc v\,\mathcal{P}_{h_1r_2}
\right)\tan\psi,
\\
\mathcal{P}_{h_2v}
&=
\csc v\,\sin\psi\,\mathcal{P}_{h_1r_1},
\\
\mathcal{P}_{h_2r_2}
&=
-\cos\psi\,\mathcal{P}_{h_1r_1},
\\
\mathcal{P}_{vr_1}
&=
\csc v\,\sin\psi
\left(
 \mathcal{P}_{h_1h_2}
 +i\cos v\,\mathcal{P}_{h_1r_2}
\right),
\\
\mathcal{P}_{vr_2}
&=
-i\cot v\,\sin\psi\,\mathcal{P}_{h_1r_1},
\\
\mathcal{P}_{r_1r_2}
&=
\cos\psi\,\mathcal{P}_{h_1h_2}
+i\cos v
\left(
 \cos\psi\,\mathcal{P}_{h_1r_2}
 -\mathcal{P}_{h_2r_1}
\right),
\\
\mathcal{P}_{h_2r_1}
&=
\frac{
 \left(\sin^2\psi+\cos^2\psi\,\sin^2v\right)
 \mathcal{P}_{h_1r_2}
 -i\cos v\,\sin^2\psi\,\mathcal{P}_{h_1h_2}
 -\cos\psi\,\sin v \sqrt{g_{\mathcal{C}}}
}{
 \cos\psi\,\sin^2v
}.
\end{aligned} \label{sphere-giant-kappa-eq}
\end{equation}

\subsection*{A geometric shortcut to the Killing spinor}

The simplicity of solution~\eqref{KillingExp} can be understood without solving
the coordinate equations: choose a reference
spinor, and fix the coordinate dependence by parallel transport.
Namely, write the Killing-spinor equation as $\mathcal D\epsilon=0$, where
\begin{equation}
\mathcal D=d+\mathcal A,\qquad
\mathcal A=\tfrac14\omega^{AB}\Gamma_{AB}+\vartheta^AT_A,
\qquad T_A=\tfrac12I\Gamma_A.
\end{equation}
Although the ordinary spin connection is curved, this
supercovariant connection is flat on the background under discussion.
Absence of torsion, in frame components, is
\begin{equation}
\mathcal F_{AB}=\tfrac14R_{AB}{}^{CD}\Gamma_{CD}+[T_A,T_B].
\end{equation}

For a factor of constant sectional curvature $K$, with all indices in
that factor,
\begin{equation}
\Omega^{CD}=K\,\vartheta^C\wedge\vartheta^D,
\qquad R_{AB}{}^{CD}
=K(\delta_A^C\delta_B^D-\delta_A^D\delta_B^C).
\end{equation}
Unit-radius $EAdS_5$ has $K=-1$. Using
$\Gamma_{CD}=\tfrac12[\Gamma_C,\Gamma_D]$ and
$\Gamma_{ba}=-\Gamma_{ab}$ therefore gives
\begin{equation}
\tfrac14R_{ab}{}^{CD}\Gamma_{CD}
=-\tfrac14(\Gamma_{ab}-\Gamma_{ba})
=-\tfrac12\Gamma_{ab}.
\end{equation}
This is the ordinary spin curvature. The flux contribution
$[T_a,T_b]=+\tfrac12\Gamma_{ab}$ cancels it. For two sphere
directions the signs reverse, and mixed terms vanish. Thus
\begin{equation}
\mathcal D^2=d\mathcal A+\mathcal A\wedge\mathcal A=0.
\end{equation}
This is flat supercovariant
transport, and the coordinate dependence can be restored using
\begin{equation}
\epsilon(x)=\operatorname{Pexp}\left(-\int_{x_0}^{x}\mathcal A\right)
\epsilon(x_0).
\end{equation}
This gives a group-theoretic construction of Killing spinors
\cite{Alonso-Alberca:2002wsh}, and the result is the same as \eqref{Killing-spinor-app}.

\section{Two-puncture solution in the global AdS} \label{app:2pt-sphere-giant}
In Sec. \ref{subsec:two-punctures} we have constructed the group element for the two puncture solution, which takes the form:
\begin{align}
    g
    &=
    e^{-iL_2(t+i\chi)}
    e^{-\chi L_2}=
    e^{-it L_2}.
\end{align}
Now, let us demonstrate that this solution describes the sphere giant graviton solution when translated to global AdS coordinates.

For the reference vectors
\begin{equation}
    h_0=(1,0,0)^T,
    \qquad
    n_0=(\cos\psi,\sin\psi,0)^T,
\end{equation}
the embedding vectors are therefore
\begin{equation}
    h=g h_0
    =
    \begin{pmatrix}
        \cosh t\\
        0\\
        -i\sinh t
    \end{pmatrix},
\end{equation}
and
\begin{equation}
    n=g n_0
    =
    \begin{pmatrix}
        \cosh t\cos\psi\\
        \sin\psi\\
        -i\sinh t\cos\psi
    \end{pmatrix}.
\end{equation}
We now continue to Lorentzian global time $T$ according to
\begin{equation}
    t=i T .
\end{equation}
Then
\[
\cosh t=\cos T,
\qquad
-i\sinh t=\sin T,
\]
and hence
\begin{equation} \label{h-lorentzian-2pt}
    h_L
    =
    \begin{pmatrix}
        \cos T\\
        0\\
        \sin T
    \end{pmatrix},
\end{equation}
while
\begin{equation}
    n_L
    =
    \begin{pmatrix}
        \cos T\cos\psi\\
        \sin\psi\\
        \sin T\cos\psi
    \end{pmatrix}.
\end{equation}
\paragraph{Mapping to global $AdS_5\times S^5$ coordinates.}
The $S^5$ metric in the symmetry-adapted coordinates is
\begin{equation}
    ds_{S^5}^2
    =
    d\nu^2
    +
    \cos^2\nu\,d\Omega_R^2
    +
    \sin^2\nu\,d\Omega_Y^2.
\end{equation}
It is useful to introduce the six Cartesian embedding coordinates
\begin{equation}
    \vec X_R=\cos\nu\,\vec n,
    \qquad
    \vec X_Y=\sin\nu\,\vec y,
    \qquad
    \vec n^{\,2}=\vec y^{\,2}=1.
\end{equation}
The quantity
\begin{equation}
    k=\cos\nu\cos\psi
\end{equation}
is constant on the BPS surface.  Define
\begin{equation}
    \ell_0=\sqrt{1-k^2}.
\end{equation}
For the two-puncture solution $\theta=\chi$, the relations derived above give
\begin{equation}
    \sin\nu
    =
    \ell_0\sin\chi,
    \qquad
    \cos\nu\sin\psi
    =
    \ell_0\cos\chi.
\end{equation}
Using the Lorentzian vector $n_L$, the first three $S^5$ embedding
coordinates are
\begin{equation}
    \cos\nu\,n_L
    =
    \begin{pmatrix}
        k\cos T\\
        \ell_0\cos\chi\\
        k\sin T
    \end{pmatrix}.
\end{equation}
After a trivial reordering of the Cartesian coordinates, we can write
\begin{align*}
    X_1 &= k\cos T,
    &
    X_2 &= k\sin T,
    \\
    X_3 &= \ell_0\cos\chi,
    &
    (X_4,X_5,X_6)
    &=
    \ell_0\sin\chi\,\vec y,
    \qquad
    \vec y\in S^2.
\end{align*}
The rotating plane therefore satisfies
\begin{equation}
    X_1+iX_2
    =
    k\,e^{iT},
\end{equation}
while the remaining four coordinates obey
\begin{equation}
    X_3^2+X_4^2+X_5^2+X_6^2
    =
    \ell_0^2.
\end{equation}
Thus the D3-brane wraps a round $S^3$ of radius $\ell_0$.
The usual global parametrization of $S^5$ is
\begin{equation}
    ds_{S^5}^2
    =
    d\vartheta^2
    +
    \cos^2\vartheta\,d\phi^2
    +
    \sin^2\vartheta\,d\Omega_3^2,
\end{equation}
with embedding coordinates
\begin{equation}
    X_1+iX_2
    =
    \cos\vartheta\,e^{i\phi},
\end{equation}
and
\begin{equation}
    (X_3,X_4,X_5,X_6)
    =
    \sin\vartheta\,\hat m,
    \qquad
    \hat m\in S^3.
\end{equation}
Comparing with the solution above gives
\begin{equation}
    \cos\vartheta_0=k,
    \qquad
    \sin\vartheta_0=\ell_0=\sqrt{1-k^2}=J/N,
    \qquad
    \phi=T .
\end{equation}
The unit vector on the wrapped three-sphere is
\begin{equation}
    \hat m
    =
    \left(
        \cos\chi,\,
        \sin\chi\,\vec y
    \right),
\end{equation}
so that
\begin{equation}
    d\Omega_3^2
    =
    d\chi^2
    +
    \sin^2\chi\,d\Omega_2^2.
\end{equation}
The AdS part of the solution sits at the center of global $AdS_5$: $\rho=0$.
Therefore the complete Lorentzian giant graviton embedding is
\begin{equation}
    \rho=0,
    \qquad
    \vartheta=\vartheta_0,
    \qquad
    \phi=T,
\end{equation}
with the D3-brane wrapping the $S^3$ parametrized by
$(\chi,\Omega_2)$.

\section{Coordinate dependence and polarization } \label{app:coordinate-dependence}

Now, let us derive that the UV-divergent terms in the on-shell action give the coordinate dependence of the three-point function, as in the case of the two-point functions~\cite{Anempodistov:2026dhi}. Contrary to the structure constant, this cannot be derived solely from the cylinder solutions near the insertion points, and one needs to use a global solution to connect the data near each insertion.

Let us consider a three-puncture curve
\begin{equation} \label{3pt-curve}
    \Gamma_{+}^{(0)}(z)= \begin{pmatrix}
        1& -\frac{2iz}{3(z^2-1)}\\ \frac{i}{z}& \frac{3z^2-1}{3(z^2-1)}
    \end{pmatrix}.
\end{equation}
The AdS embedding vector in its $2 \times 2$ matrix representation is reconstructed as $H(z,z^*) = g(z,z^*)\, H_0 \, g^{-1}(z,z^*)$, and can be parametrized as
\begin{equation}
    H= \begin{pmatrix}
        h& -ib\\ -ic& -h
    \end{pmatrix}, \qquad bc-h^2=1.
\end{equation}
Identifying the embedding space coordinates with these parameters as
\begin{equation}
    X_0 = \frac{b+c}{2}, \qquad X_1 =  \frac{c-b}{2}, \qquad X_2 = h,
\end{equation}
one obtains the hyperboloid restriction
\begin{equation}
    X_0^2-X_1^2-X_2^2=bc-h^2=1.
\end{equation}
The Poincar\'e coordinates can be introduced as
\begin{equation}
    Z = \frac{1}{X_0+X_1}=\frac{1}{c}, \qquad T = \frac{X_2}{X_0+X_1}=\frac{h}{c},
\end{equation}
and the induced metric on the hyperboloid reads
\begin{equation}
    ds^2 = \frac{dZ^2+dT^2}{Z^2}.
\end{equation}
Then, $H$ can be represented in terms of the Poincar\'e coordinates as
\begin{equation}
    H= \frac{1}{Z}\begin{pmatrix}
        T& -i(T^2+Z^2)\\ -i& -T
    \end{pmatrix}.
\end{equation}
Now, using
\begin{align}
    \Gamma_-(z^*)&= L_3 
\Gamma_+(z)^*L_3^{-1}\\
M(z, z^*)&= \Gamma_-^{-1} \Gamma_+, \qquad \sin^2\theta = -M_{12}M_{21},
\end{align}
One can reconstruct the embedding $H$ from the form of the holomorphic curve $\Gamma_+$ as
\begin{equation}
    \zeta_{\pm} \equiv \Gamma_{\pm} L_3 \Gamma_{\pm}^{-1}, \qquad H = \frac{\zeta_+-\zeta_-}{\sin\theta}.
\end{equation}
Denoting for $z=x+iy$
\begin{equation}
    q \equiv x^2+y^2, \qquad D = q \big( (x-1)^2+y^2 \big)\big( (x+1)^2+y^2 \big),
\end{equation}
and reconstructing the embedding $H$ for the curve \eqref{3pt-curve} one obtains
\begin{equation}
    H= \frac{1}{\sqrt{2D (1+3q)}}\begin{pmatrix}
        -4xq& -2iq(1+q)\\ -i(1+4y^2+3q^2)& 4xq
    \end{pmatrix}.
\end{equation}
From this we derive that the Poincar\'e coordinates are related to the worldsheet coordinates $x$ and $y$ as
\begin{equation} \label{poincare-zero}
    \begin{aligned}
        T = \frac{-4xq}{1+4y^2+3q^2},\qquad 
        Z = \frac{\sqrt{2D(1+3q)}}{1+4y^2+3q^2},
    \end{aligned}
\end{equation}
where $q$ and $D$ are defined above. One can see that under this map the three insertion points in the worldsheet coordinates $(z_1,z_2,z_3)=(1,0,-1)$ are mapped to the following points on the Poincar\'e boundary $Z=0$: $(T_1,T_2,T_3)=(-1,0,1)$ respectively. 

To put the boundary insertions at arbitrary points, let us act on the reference solution \eqref{3pt-curve} with a M\"obius transformation. On the boundary line it is realized as 
\begin{equation}
    f(T) = \frac{\alpha T + \beta}{\gamma T + \delta}, \qquad f(T_i) = x_i, \qquad \alpha \delta -\beta \gamma=1.
\end{equation}
Solving the conditions $f(T_i) = x_i$, with the assumption $x_1<x_2<x_3$, one relates the parameters of the transformation to the insertion points as
\begin{equation}
        \begin{aligned}
            \alpha= \frac{x_2(x_1+x_3)-2x_1 x_3}{\sqrt{2 (x_2-x_1)(x_3-x_2)(x_3-x_1)}},\qquad 
            \beta = \frac{x_2 (x_3-x_1)}{{\sqrt{2 (x_2-x_1)(x_3-x_2)(x_3-x_1)}}},\\
            \gamma = \frac{2x_2 - x_1-x_3}{{\sqrt{2 (x_2-x_1)(x_3-x_2)(x_3-x_1)}}},\qquad 
            \delta = \frac{x_3-x_1}{{\sqrt{2 (x_2-x_1)(x_3-x_2)(x_3-x_1)}}}.
        \end{aligned}
    \end{equation}
On the curve the M\"obuis transformation act as
\begin{equation}
    \Gamma^{(x)}_{\pm} = U \Gamma^{(0)}_{\pm}, \qquad U = \begin{pmatrix}
        \alpha & i \beta \\ -i \gamma & \delta
    \end{pmatrix}.
\end{equation}
Under this transformation, the connecting matrix is unchanged
\begin{equation}
    M^{(x)} = (U \Gamma_-^{(0)})^{-1} U \Gamma_+^{(0)} = M^{{(0)}},
\end{equation}
and the AdS embedding then transforms as
\begin{equation}
    H^{(x)} = U H U^{-1}.
\end{equation}
Explicitly multiplying these matrices, one finds that the $Z_x$ Poincar\'e coordinate for the transformed curve is related to the reference solution \eqref{poincare-zero} as
\begin{equation}
    Z_x = \frac{Z}{(\gamma T + \delta)^2 + \gamma^2 Z^2}.
\end{equation}

Now, introduce local cylinder coordinates near each puncture:
\begin{equation}
    z-z_a = r_a e^{i \chi_a} = e^{t_a+i \chi_a}.
\end{equation}
Taking near puncture limit $r_i \to 0$, one finds
\begin{equation}
    Z_x = \sqrt{2} \lambda_i r_i + O(r_i^2), \qquad r_i \to 0,
\end{equation}
where
\begin{equation}
    \lambda_i \equiv f'(T_i) = \frac{1}{(\gamma T_i +\delta)^2}.
\end{equation}
Now, putting a cutoff at $Z_x=\eps$, one finds
\begin{equation}
    r_i^{\text{cut}}  = \frac{\eps}{\sqrt{2}\lambda_i},
\end{equation}
or in terms of the worldsheet time coordinate
\begin{equation}
    t_i^{\text{cut}} = \log r_i^{\text{cut}} = \log \eps - \log \sqrt{2}-\log \lambda_i. 
\end{equation}

Now, from the Sec. \ref{sec:sphere-boundary-terms} we know that the boundary terms give two contributions, one of which is relevant for the structure constant, and the other UV-divergent contribution to the Euclidean on-shell action is
\begin{equation}
    I^{\text{div}} = - \sum_{a=1}^3 J_a t_a,
\end{equation}
which, modulo constant and cut-off dependent terms, reads
\begin{equation}
    I^{\text{div}} = - \sum_{a=1}^3 J_a \log \lambda_a.
\end{equation}
Now, denoting
\begin{equation}
    d_{ij} \equiv x_j-x_i,
\end{equation}
one has
\begin{equation}
    \lambda_1 = \frac{1}{(\delta-\gamma)^2} = \frac{d_{12}d_{13}}{2 d_{23}}, \qquad \lambda_2 = \frac{1}{\delta^2} =\frac{2 d_{12} d_{23}}{d_{13}}, \qquad \lambda_3 =  \frac{1}{(\delta+ \gamma)^2} = \frac{d_{13} d_{23}}{2 d_{12}}.
\end{equation}
Then, contribution of the UV-divergent terms reads
\begin{equation}
    I^{\text{div}} = (J_1+J_2-J_3) \log d_{12} + (J_2 +J_3-J_1) \log d_{23} + (J_1+J_3-J_2) \log \frac{d_{13}}{2}.
\end{equation}
Subtracting again the constant term yields
\begin{equation}
    e^{-I^{\text{div}}} \sim 
    \frac{1}{|x_1-x_2|^{J_1+J_2-J_3} |x_1-x_3|^{J_1+J_3-J_2} |x_2-x_3|^{J_2+J_3-J_1}},
\end{equation}
which is the required coordinate dependence of the three-point function of the primary operators.

Now, let us also derive the polarization near each insertion for the solution \eqref{3pt-curve}. 
First, note that we can write
\begin{equation}
    \zeta_+(z) = L_3 + \frac{A_-}{z+1}+\frac{A_0}{z}+\frac{A_+}{z-1},
\end{equation}
where
\begin{equation}
    \begin{aligned}
        A_- = \frac{1}{3}\begin{pmatrix}
        i & 1 \\ 1  & -i
    \end{pmatrix},\qquad 
    A_0 = \frac{1}{3}\begin{pmatrix}
        0 & 0 \\ 1  & 0
    \end{pmatrix},\qquad 
    A_+ = \frac{1}{3}\begin{pmatrix}
        -i & 1 \\ 1  & i
    \end{pmatrix}.
    \end{aligned}
\end{equation}
For the $\zeta_-(z^*)$ exactly the same formula holds with $z \to z^*$. Under the identification $\boldsymbol{v} = v^i L_i$, the residues $A_i$ specify three complex null vectors as
\begin{equation}
    \begin{aligned}
        A_- = \frac{2i}{3} (L_1+i L_3), \qquad A_0 = \frac{i}{3} (L_1-iL_2), \qquad A_+ = \frac{2i}{3} (L_1-iL_3),
    \end{aligned}
\end{equation}
with the null directions
\begin{equation} \label{polarization}
    p_- = (1,0,i), \qquad p_0 = (1,i,0),\qquad p_+ = (1,0,-i).
\end{equation}

Now, we want to see which $S^5$ directions the D3-brane sweeps near each insertion. Recall that
\begin{equation}
    S^5: \qquad (X_R,X_Y),
\end{equation}
where
\begin{equation}
    X_R = \cos \nu \, g \begin{pmatrix}
        \cos \psi\\
        \sin \psi\\
        0
    \end{pmatrix}.
\end{equation}
The three-dimensional rotation by the action of the group element $g$ can be represented in the $2 \times 2$ representation by conjugation:
\begin{equation}
    g \cdot \boldsymbol{v} \quad \longleftrightarrow \quad g (v^i L_i)g^{-1},
\end{equation}
and one can rewrite
\begin{equation}
    X_R = g (\cos\nu \cos \psi L_1 + \cos\nu \sin \psi L_2 ) g^{-1} = k \,g L_1 g^{-1} + \ell_0 \cos\theta \,g L_2 g^{-1}.
\end{equation}
Then, from the definition of $\zeta_{\pm}$ one has
\begin{equation}
    \begin{aligned}
        \zeta_+  = g (\cos\theta L_3 + \sin\theta L_1)g^{-1},\qquad 
        \zeta_-= g (\cos\theta L_3 - \sin\theta L_1)g^{-1},
    \end{aligned}
\end{equation}
and
\begin{equation}
    X_R = \frac{k (\zeta_+-\zeta_-) - \ell_0 [ \zeta_+,\zeta_-]}{2\sin\theta}.
\end{equation}

Near each insertion $z=z_a$, one has
\begin{equation}
    \zeta_+ (z) = \frac{A_{a}}{z-z_a}+B_a + O(z-z_a),
\end{equation}
where
\begin{equation}
    B_+ = L_3 +A_0+\frac{A_-}{2}, \qquad B_0 = L_3 + A_- - A_+,\qquad B_- = L_3 - A_0- \frac{A_+}{2}.
\end{equation}
Using the fact that $[A_a,B_a] = \frac{i}{3} A_a$ and rewriting in the polar coordinates $z-z_a = r e^{i \chi}$, one obtains
\begin{equation}
    X_R \sim \frac{1}{r} \big( k-i\frac{\ell_0}{3} \big) A_a + O(r^{0}), \qquad z \to z_a,
\end{equation}
i.e. near each insertion the embedding vector $X_R$ is polarized the same way as the null complex vectors $p_i$ \eqref{polarization} encoded in the matrices $A_a$. Identifying these direction with the complex scalar polarization, one obtains
\begin{equation}
    p_i \cdot \Phi_i = \begin{cases}
    \Phi_1 + i\Phi_3, \qquad z \to -1,\\
    \Phi_1 - i \Phi_2, \qquad z \to 0,\\
    \Phi_1 - i \Phi_3, \qquad z \to 1,
    \end{cases}
\end{equation}
which agrees with the gauge theory expectation. In other words, near each insertion the D3-brane solution \eqref{3pt-curve} wraps an $S^3$: at $z \to \pm1$ the wrapped $S^3$ is the same (with opposite direction of rotation of the brane), and at $z\to 0$ the brane wraps another $S^3$. The two three-spheres have a common $S^2$, which is preserved at every point of the worldvolume of the brane.

\section{AdS giant gravitons}\label{app:AdS giants}

\subsection*{Kappa-symmetry projection equations}
Now, let us consider $v=0$ branch and the projection
\begin{equation}
    \Gamma_\kappa\eta= \Gamma_{\mathcal{C}}\Gamma_{X_1 X_2}\eta= \sqrt{g_{\mathcal{C}}}\,\eta,
\end{equation}
The simplified set of necessary conditions on the components $\mathcal{P}_{AB}$ are
\begin{equation}
\begin{aligned}
    (1-\Pi_D)\,e^{\frac{\psi}{2}\mathcal{I}\Gamma_{r_2}} e^{\frac{u}{2}\mathcal{I}\Gamma_u}\Gamma_{\mathcal{C}}\Gamma_{X_1 X_2}e^{-\frac{u}{2}\mathcal{I}\Gamma_u} e^{-\frac{\psi}{2}\mathcal{I}\Gamma_{r_2}}  \Pi_D&=0\\
      \Pi_D \,e^{\frac{\psi}{2}\mathcal{I}\Gamma_{r_2}} e^{\frac{u}{2}\mathcal{I}\Gamma_u}\Gamma_{\mathcal{C}}\Gamma_{X_1 X_2}e^{-\frac{u}{2}\mathcal{I}\Gamma_u} e^{-\frac{\psi}{2}\mathcal{I}\Gamma_{r_2}}  \Pi_D&=\sqrt{g_{\mathcal{C}}}\,\Pi_D,
\end{aligned}
\end{equation}
where the residual spinor projector is
\begin{equation}
 \Pi_D=\frac14(1-i\Gamma_{h_1 r_1})(1-i\Gamma_{h_2 r_2})
 =\frac14(1-i\Gamma_{h_1 r_1}-i \Gamma_{h_2 r_2}+\Gamma_{h_1 h_2 r_1 r_2}).
\end{equation}
The first projection gives six homogeneous equations. On the noncollapsed
patch $\sinh u\ne0$, they are
\begin{equation}
 \begin{aligned}
 P_{h_2 r_2}+\cos \psi\,P_{h_1 r_1}&=0,\\
 \sinh u\,P_{u h_2}-\sin \psi\,\cosh u\,P_{h_1 r_1}&=0,\\
 \sinh u\,P_{u h_1}+\sin \psi\,\cosh u\,P_{h_2 r_1}-i \sin \psi\,P_{r_1 r_2}&=0,\\
 \cosh u\,P_{u h_1}+i \cos \psi\,P_{u r_1}+\sin \psi\,\sinh u\,P_{h_2 r_1}&=0,\\
 \cosh u\,P_{u h_2}+i P_{u r_2}-\sin \psi\,\sinh u\,P_{h_1 r_1}&=0,\\
 P_{h_1 h_2}+i \cosh u\,P_{h_1 r_2}-\cos \psi\,P_{r_1 r_2}-i \cos \psi\,\cosh u\,P_{h_2 r_1}&=0.
 \end{aligned}
 \label{eq:homogeneous}
\end{equation}
The second projection condition is
\begin{equation}
 i \sinh u\,(P_{h_1 r_2}-\cos \psi\,P_{h_2 r_1})-\sin \psi\,P_{u r_1}=1.
 \label{eq:normalization-projection}
\end{equation}
Introduce the one-form
\begin{equation}
 \alpha=\sinh u\,\cos \psi\,\vartheta^{u}+i \sin \psi\,\vartheta^{h_2}-\cosh u\,\sin \psi\,\vartheta^{r_2}.
 \label{eq:alpha}
\end{equation}
Four independent combinations of \eqref{eq:homogeneous} give
\begin{equation}
 \alpha_AP^{AB}=0.
 \label{eq:alpha-contraction}
\end{equation}
Using the expressions for the coframe, one has
\begin{equation}
 \alpha=\sinh u\,\cos \psi\,d u-\cosh u\,\sin \psi\,d\psi=d(\cosh u\,\cos \psi).
\end{equation}
Therefore the embedding lies on a level surface
\begin{equation}
 k\equiv\cosh u\cos\psi=\text{constant},\qquad
 d\psi=\frac{\sinh u\,\cos \psi}{\cosh u\,\sin \psi}\,d u.
 \label{eq:k}
\end{equation}
An orthonormal coframe adapted to the level surface is
\begin{equation}
 \begin{aligned}
 n&=\frac{\alpha}{\sinh u},\qquad
 \varepsilon^1=\vartheta^{h_1},\qquad \varepsilon^2=\vartheta^{r_1},\\
 \varepsilon^3&=\frac{\cosh u\,\vartheta^{h_2}+i\vartheta^{r_2}}{\sinh u},\\
 \varepsilon^4&=\sin \psi\,\vartheta^{u}
              -\frac{\cos \psi}{\sinh u}(i \vartheta^{h_2}-\cosh u\,\vartheta^{r_2}).
 \end{aligned}
 \label{eq:adapted-frame}
\end{equation}
On the BPS locus
\begin{equation}
 \begin{aligned}
 \varepsilon^1&=i \cosh u\,\tau_2,&
 \varepsilon^2&=\sin \psi\,\tau_1-\cos \psi\,\tau_2,\\
 \varepsilon^3&=\frac{i \cos \psi}{\cosh u\,\sin \psi}\,d u-i \sinh u\,\tau_3,&
 \varepsilon^4&=\frac{d u}{\sin \psi}.
 \end{aligned}
 \label{eq:leaf-frame}
\end{equation}

Define
\begin{equation}
 \begin{aligned}
 \Sigma_1&=\varepsilon^1\wedge\varepsilon^2+\varepsilon^3\wedge\varepsilon^4,\\
 \Sigma_2&=\varepsilon^1\wedge\varepsilon^4+\varepsilon^2\wedge\varepsilon^3,\\
 \Sigma_3&=-\varepsilon^1\wedge\varepsilon^3+\varepsilon^2\wedge\varepsilon^4.
 \end{aligned}
 \label{eq:Sigma-definitions}
\end{equation}
After imposing $\iota^*\alpha=0$, the remaining two homogeneous
conditions are
\begin{equation}
 \iota^*\Sigma_1=0,\qquad \iota^*\Sigma_2=0.
 \label{eq:Sigma-zero}
\end{equation}
The two forms have exact representatives on the BPS locus:
\begin{equation}
 \begin{aligned}
 \Sigma_1&= d(i\cosh u\,\sin \psi\,\tau_3),\\
 \Sigma_2&=-  d\bigl[i\sinh u\,(\cos \psi\,\tau_1+\sin \psi\,\tau_2)\bigr].
 \end{aligned}
 \label{eq:exact-Sigmas}
\end{equation}

The two-form entering the inhomogeneous projection is
\begin{equation}
 \Xi=i \sinh u\,(\vartheta^{h_1}\wedge \vartheta^{r_2}-\cos \psi\, \vartheta^{h_2}\wedge \vartheta^{r_1})-\sin \psi\, \vartheta^{u}\wedge \vartheta^{r_1}.
\end{equation}
On the BPS locus it obeys
\begin{equation}
 \Xi=\Sigma_3+i k\Sigma_2.
\end{equation}
Therefore \eqref{eq:normalization-projection} and
\eqref{eq:Sigma-zero} imply
\begin{equation}
 \Sigma_3(P)=1,\qquad
 \iota^*\Sigma_3=\text{vol}_{\C}.
 \label{eq:area}
\end{equation}
The BPS conditions therefore are
\begin{equation}
 \iota^*dk=0,\qquad
 \iota^*\Sigma_1=\iota^*\Sigma_2=0,\qquad
 \iota^*\Sigma_3=\text{vol}_{\C}.
 \label{eq:geometric-BPS}
\end{equation}

\subsection*{Complex structure and holomorphic embeddings}
\label{sec:complex}

Introduce
\begin{equation}
 \begin{aligned}
 \zeta^1&=\varepsilon^1-i\varepsilon^3,&
 \widetilde\zeta^1&=\varepsilon^1+i\varepsilon^3,\\
 \zeta^2&=\varepsilon^2+i\varepsilon^4,&
 \widetilde\zeta^2&=\varepsilon^2-i\varepsilon^4.
 \end{aligned}
 \label{eq:complex-frame}
\end{equation}
These forms satisfy
\begin{equation}
 \begin{aligned}
 \Omega&=\zeta^1\wedge\zeta^2=\Sigma_1+i\Sigma_2,\\
 \widetilde\Omega&=\widetilde\zeta^1\wedge\widetilde\zeta^2
                  =\Sigma_1-i\Sigma_2,\\
 \Sigma_3&=\frac{i}{2}\left(
 \zeta^1\wedge\widetilde\zeta^1+
 \zeta^2\wedge\widetilde\zeta^2\right).
 \end{aligned}
 \label{eq:complex-forms}
\end{equation}
Moreover,
\begin{equation}
 \Sigma_i\wedge\Sigma_j=2\delta_{ij}\,
 \varepsilon^1\wedge\varepsilon^2\wedge\varepsilon^3\wedge\varepsilon^4.
\end{equation}
We may choose
local worldsheet coordinates such that
\begin{equation}
 \iota^*\zeta^a(\partial_{\bar z})=0,\qquad
 \iota^*\widetilde\zeta^a(\partial_z)=0.
 \label{eq:holomorphicity}
\end{equation}
In the original Maurer--Cartan forms,
\begin{equation}
 \begin{aligned}
 \zeta^1&=i \cosh u\,\tau_2-\sinh u\,\tau_3+\frac{\cos \psi}{\cosh u\,\sin \psi}d u,\\
 \zeta^2&=\sin \psi\,\tau_1-\cos \psi\,\tau_2+\frac{i}{\sin \psi}d u,\\
 \widetilde\zeta^1&=i \cosh u\,\tau_2+\sinh u\,\tau_3-\frac{\cos \psi}{\cosh u\,\sin \psi}d u,\\
 \widetilde\zeta^2&=\sin \psi\,\tau_1-\cos \psi\,\tau_2-\frac{i}{\sin \psi}d u.
 \end{aligned}
 \label{eq:zeta-MC}
\end{equation}

\subsection*{Rotated variables and the reduced connection}
\label{sec:connection}

Define the rotated group element
\begin{equation}
 \widetilde g=g e^{\psi L_3},\qquad
 \widetilde g^{-1} d \widetilde g=\widetilde\tau_i L_i.
\end{equation}
Its Maurer--Cartan forms are
\begin{equation}
 \begin{aligned}
 \widetilde\tau_1&=\cos \psi\,\tau_1+\sin \psi\,\tau_2,\\
 \widetilde\tau_2&=-\sin \psi\,\tau_1+\cos \psi\,\tau_2,\\
 \widetilde\tau_3&=\tau_3+d \psi.
 \end{aligned}
 \label{eq:rotated-MC}
\end{equation}
They obey the same equations as $\tau_i$. Equations
\eqref{eq:holomorphicity} become
\begin{equation}
 \begin{aligned}
 \widetilde\tau_{2,\bar z}&=i\frac{\partial_{\bar z}u}{\sin \psi},&
 \widetilde\tau_{1,\bar z}&=-i\frac{\sinh u}{\cosh u\,\sin \psi}\,
                             \widetilde\tau_{3,\bar z},\\
 \widetilde\tau_{2,z}&=-i\frac{\partial_z u}{\sin \psi},&
 \widetilde\tau_{1,z}&=i\frac{\sinh u}{\cosh u\,\sin \psi}\,
                         \widetilde\tau_{3,z}.
 \end{aligned}
 \label{eq:first-order-u}
\end{equation}
For example, $\zeta^2=-\widetilde\tau_2+\frac{i d u}{\sin \psi}$ fixes the first
column. In $\zeta^1$, the derivative terms then cancel by
$d\psi=\sinh u\,\cos \psi\,d u/(\cosh u\,\sin \psi)$, giving the second column.

For $k^2\ne1$, choose a branch of $\ell$ with $\ell^2=1-k^2$ and set
\begin{equation}
 \sinh u=\ell\sinh\theta,\qquad
 \cosh u\sin\psi=\ell\cosh\theta.
 \label{eq:theta}
\end{equation}
This implies
\begin{equation}
 d\theta=\frac{d u}{\sin \psi},\qquad
 \frac{\sinh u}{\cosh u\,\sin \psi}=\tanh\theta.
\end{equation}
The reduced equations are
\begin{equation}
 \begin{aligned}
 \widetilde\tau_{2,\bar z}&=i\partial_{\bar z}\theta,&
 \widetilde\tau_{1,\bar z}&=-i\tanh\theta\,
                              \widetilde\tau_{3,\bar z},\\
 \widetilde\tau_{2,z}&=-i\partial_z\theta,&
 \widetilde\tau_{1,z}&=i\tanh\theta\,
                          \widetilde\tau_{3,z}.
 \end{aligned}
\end{equation}
Introduce initially independent functions $\mu,\bar\mu$ by
\begin{equation}
 \widetilde\tau_{3,z}=\cosh\theta\,\mu,\qquad
 \widetilde\tau_{3,\bar z}=\cosh\theta\,\bar\mu.
\end{equation}
Then
\begin{equation}
 \begin{aligned}
 A_z=\widetilde g^{-1}\partial_z\widetilde g
 &=i\sinh\theta\,\mu L_1-i\partial_z\theta\,L_2
   +\cosh\theta\,\mu L_3,\\
 A_{\bar z}=\widetilde g^{-1}\partial_{\bar z}\widetilde g
 &=-i\sinh\theta\,\bar\mu L_1+i\partial_{\bar z}\theta\,L_2
   +\cosh\theta\,\bar\mu L_3.
 \end{aligned}
 \label{eq:connection}
\end{equation}
This has the algebraic form of the sphere-branch connection after
continuing its reduced angle according to
$\theta_{\mathrm{sph}}=-i\theta$, with the group variable changed to
$\widetilde g$.

The flatness condition
\begin{equation}
 \partial_zA_{\bar z}-\partial_{\bar z}A_z+[A_z,A_{\bar z}]=0
\end{equation}
is equivalent to
\begin{equation}
 \begin{aligned}
 \partial_z\partial_{\bar z}\theta
 -\frac12\mu\bar\mu\sinh2\theta&=0,\\
 \partial_z(\bar\mu\sinh\theta\cosh\theta)
 +\mu\partial_{\bar z}\theta&=0,\\
 \partial_{\bar z}(\mu\sinh\theta\cosh\theta)
 +\bar\mu\partial_z\theta&=0.
 \end{aligned}
 \label{eq:flatness}
\end{equation}
In particular, $\mu$ and $\bar\mu$ cannot generally be assumed to be
prescribed holomorphic and antiholomorphic functions.

The two local factorizations are
\begin{equation}
 \begin{aligned}
 \widetilde g&=\Gamma_+(z)e^{\bar\sigma L_3}e^{i\theta L_2},&
 \partial_{\bar z}\bar\sigma&=\bar\mu,\\
 \widetilde g&=\Gamma_-(\bar z)e^{\sigma L_3}e^{-i\theta L_2},&
 \partial_z\sigma&=\mu.
 \end{aligned}
 \label{eq:factorizations}
\end{equation}
Compatibility requires
\begin{equation}
 \Gamma_-^{-1}(\bar z)\Gamma_+(z)
 =e^{\sigma L_3}e^{-2i\theta L_2}e^{-\bar\sigma L_3}.
 \label{eq:connecting-matrix}
\end{equation}
A compatible reality condition must determine the relation between
$\Gamma_+$ and $\Gamma_-$. The original variables are reconstructed from
\begin{equation}
 g=\widetilde g e^{-\psi L_3},\qquad
 \sinh u=\ell\sinh\theta,\qquad \cos\psi=\frac{k}{\cosh u},
\end{equation}
with branches chosen consistently with \eqref{eq:theta}.

\subsection*{The symmetric two-puncture solution}
\label{sec:two-puncture}

Choose the generators
\begin{equation}
 \begin{aligned}
 L_1&=\begin{pmatrix}0&0&0\\0&0&-1\\0&1&0\end{pmatrix},&
 L_2&=\begin{pmatrix}0&0&1\\0&0&0\\-1&0&0\end{pmatrix},&
 L_3&=\begin{pmatrix}0&-1&0\\1&0&0\\0&0&0\end{pmatrix},
 \end{aligned}
 \label{eq:two-generators}
\end{equation}
and let
\begin{equation}
 g_0=e^{-\frac{\pi}{2}L_1}
 =\begin{pmatrix}1&0&0\\0&0&1\\0&-1&0\end{pmatrix},
 \qquad
 w=\log z=t_E+i \chi,\qquad
 \bar w=\log\bar z=t_E-i \chi.
 \label{eq:two-coordinates}
\end{equation}

On the physical contour $\bar z=z^*$; before selecting that contour
the two variables can be treated independently.
The holomorphic and antiholomorphic data are
\begin{equation}
 \Gamma_+(z)=g_0e^{i L_2\log z},
 \qquad
 \Gamma_-(\bar z)=g_0e^{i L_2\log\bar z}.
 \label{eq:two-curves}
\end{equation}
In particular,
\begin{equation}
 \Gamma_+^{-1}d \Gamma_+=i L_2\frac{d z}{z}.
 \label{eq:two-poles}
\end{equation}
This one-form has poles at $z=0$ and $z=\infty$.
The eigenvalues of $i L_2$ are $0,1,-1$, so the matrix entries
of $\Gamma_+$ are linear combinations of $1,z,z^{-1}$.
The logarithm in \eqref{eq:two-curves} therefore introduces no
additional branch points in the group-valued curve.

For these data the connecting matrix is
\begin{equation}
 \Gamma_-^{-1}\Gamma_+
 =e^{i(w-\bar w)L_2}.
\end{equation}
Comparing with \eqref{eq:connecting-matrix}, choose the continuous branch
\begin{equation}
 \sigma=\bar\sigma=0,\qquad
 \theta=\frac{\bar w-w}{2}=-i\chi,\qquad
 \mu=\bar\mu=0.
 \label{eq:two-theta}
\end{equation}
The two factorizations now agree:
\begin{equation}
 \begin{aligned}
 \widetilde g
 &=\Gamma_+(z)e^{i\theta L_2}
   =g_0e^{i(w+\theta)L_2}\\
 &=\Gamma_-(\bar z)e^{-i\theta L_2}
   =g_0e^{i(\bar w-\theta)L_2}
   =g_0e^{i t_E L_2}.
 \end{aligned}
 \label{eq:two-gtilde-exponential}
\end{equation}

The conserved leaf parameter fixes the giant's size. For a noncollapsed
AdS giant, set
\begin{equation}
 k=\cosh\rho_0,\qquad
 \ell=i\sinh\rho_0,\qquad
 \rho_0>0.
 \label{eq:two-radius}
\end{equation}
Then $\ell^2=1-k^2$. Substituting $\theta=-i\chi$ into
\eqref{eq:theta} and using \eqref{eq:k} yields
\begin{equation}
 \begin{aligned}
 \sinh u&=\sinh\rho_0\sin\chi,\\
 \cosh u\sin\psi&=i\sinh\rho_0\cos\chi,\\
 \cosh u\cos\psi&=\cosh\rho_0.
 \end{aligned}
 \label{eq:two-scalars}
\end{equation}

With $\boldsymbol e_1=(1,0,0)^T$, the original definitions are
\begin{equation}
 g=\widetilde g e^{-\psi L_3},\qquad
 \boldsymbol h=g\boldsymbol e_1,\qquad
 \boldsymbol n=g e^{\psi L_3}\boldsymbol e_1.
 \label{eq:two-reconstruct}
\end{equation}
Here $\boldsymbol n$ is the sphere embedding vector, distinct from
the normal one-form $n$ in \eqref{eq:adapted-frame}.
Thus the rotated group element gives
\begin{equation}
 \boldsymbol n=\widetilde g\boldsymbol e_1,\qquad
 \boldsymbol h=\widetilde g
       \begin{pmatrix}\cos\psi\\-\sin\psi\\0\end{pmatrix}.
\end{equation}
Multiplication gives
\begin{equation}
 \boldsymbol n=
 \begin{pmatrix}\cosh t_E\\-i\sinh t_E\\0\end{pmatrix},
 \qquad
 \boldsymbol h=
 \begin{pmatrix}
  \cos\psi\cosh t_E\\
  -i\cos\psi\sinh t_E\\
  \sin\psi
 \end{pmatrix}.
 \label{eq:two-hn}
\end{equation}
Fix the embedding coordinate identification
to be
\begin{equation}
 (Y_{-1},-i Y_0,i Y_4)=\cosh u\,\boldsymbol h,
 \qquad
 (Y_1,Y_2,Y_3)=\sinh u\,\widehat x,
 \qquad \widehat x\in S_X^2.
 \label{eq:two-ambient-map}
\end{equation}
Comparing with Euclidean global coordinates gives
\begin{equation}
 \rho=\rho_0,\qquad
 \Omega_3=(\cos\chi,\sin\chi\,\widehat x),\qquad
 d\Omega_3^2=d\chi^2+\sin^2\chi\,d\Omega_X^2.
 \label{eq:two-global-solution}
\end{equation}
On the sphere
\begin{equation}
 \boldsymbol n=(\cos\phi,\sin\phi,0)^T,\qquad
 \phi=-i t_E.
\end{equation}
Putting $t_E=i t_L$ then gives
$\boldsymbol n=(\cos t_L,\sin t_L,0)^T$ and $\phi=t_L$.
Since $d\boldsymbol n\cdot d \boldsymbol n=-d t_E^2$,
the full Euclidean induced metric is
\begin{equation}
 \begin{aligned}
 d s_{\mathrm{D3}}^2
 &=\cosh^2\rho_0\,d t_E^2
   +\sinh^2\rho_0\,d\Omega_3^2
   +d\boldsymbol n\cdot d\boldsymbol n\\
 &=\sinh^2\rho_0
   \left(d t_E^2+d\chi^2+\sin^2\chi\,d\Omega_X^2\right).
 \end{aligned}
 \label{eq:two-full-metric}
\end{equation}

\subsection*{Cylinder near a puncture}

Now let us derive the local cylinder solution. 
Near a puncture at $z=z_a$, introduce
\begin{equation}
 w=\log(z-z_a)=t_E+i \chi,\qquad
 \bar w=\log(\bar z-\bar z_a)=t_E-i \chi.
 \label{eq:cyl-coordinate}
\end{equation}
Consider cylinder ansatz with no $t_E$ dependence
\begin{equation}
 \theta=\theta(\chi),\qquad
 \mu=\mu(\chi),\qquad
 \bar\mu=\bar\mu(\chi),
 \label{eq:cyl-ansatz}
\end{equation}
for which system of equations \eqref{eq:flatness} reduces to
\begin{equation}
 \begin{aligned}
 \theta''&=4\mu\bar\mu\,\sinh\theta\cosh\theta,\\
 \mu\theta'&=\bigl(\bar\mu\sinh\theta\cosh\theta\bigr)',\\
 \bar\mu\theta'&=\bigl(\mu\sinh\theta\cosh\theta\bigr)',
 \end{aligned}
 \label{eq:cyl-odes}
\end{equation}
where primes denote derivatives with respect to $\chi$.

Similarly as for the sphere giant case, we can find the first integrals to be
\begin{equation}
 \mu=\bar\mu
 =\frac{i\cosh\theta_a}{2\cosh^2\theta},
 \qquad
 \theta'^2=
       \frac{\cosh^2\theta_a}{\cosh^2\theta}-1,
 \label{eq:cyl-turning-point}
\end{equation}
and the explicit profile is
\begin{equation}
 \begin{aligned}
 \sinh\theta(\chi)&=\sinh\theta_a\sin(\chi),\\
 \mu(\chi)=\bar\mu(\chi)
 &=\frac{i\cosh\theta_a}     {2\left[1+\sinh^2\theta_a\sin^2(\chi)\right]}.
 \end{aligned}
 \label{eq:cyl-profile}
\end{equation}
For this solution the connection becomes
\begin{equation}
 \begin{aligned}
 A_{t_E}=-\theta'L_2
       +\frac{i\cosh\theta_a}{\cosh\theta}L_3,\qquad 
 A_\chi=-\frac{i\cosh\theta_a\sinh\theta}
                         {\cosh^2\theta}L_1.
 \end{aligned}
 \label{eq:cyl-regular-connection}
\end{equation}
Define a rotation angle $\beta(\chi)$ by
\begin{equation}
 \cos\beta
 =\frac{i\sinh\theta_a\cos(\chi)}{\cosh\theta},
 \qquad
 \sin\beta=-\frac{\cosh\theta_a}{\cosh\theta}.
 \label{eq:cyl-beta}
\end{equation}
Equation \eqref{eq:cyl-profile} ensures that
$\cos^2\beta+\sin^2\beta=1$. It also implies
\begin{equation}
 \cos\beta={i\theta'},
 \qquad
 \beta'=-\frac{i\cosh\theta_a\sinh\theta}
                              {\cosh^2\theta}.
\end{equation}
Using $g_0$ from \eqref{eq:two-coordinates}, a representative solution is
\begin{equation}
 \widetilde g(t_E,\chi)
 =g_0e^{i t_E L_2}e^{\beta(\chi)L_1}.
 \label{eq:cyl-gtilde}
\end{equation}
The original scalar coordinates are reconstructed from
\eqref{eq:theta} and \eqref{eq:k}:
\begin{equation}
 \sinh u=\ell\sinh\theta,\qquad
 \cosh u\sin\psi=\ell\cosh\theta,\qquad
 \cosh u\cos\psi=k.
\end{equation}
Therefore
\begin{equation}
 \begin{aligned}
 \sinh u(\chi)&=\ell\sinh\theta_a\sin(\chi),\\
 \cos\psi(\chi)
 =\frac{k}{\sqrt{1+\ell^2\sinh^2\theta_a\sin^2(\chi)}},\qquad 
 \sin\psi(\chi)
 &=\frac{\ell\cosh\theta(\chi)}
        {\sqrt{1+\ell^2\sinh^2\theta_a\sin^2(\chi)}}.
 \end{aligned}
 \label{eq:cyl-scalars}
\end{equation}
The group element and embedding vectors follow from
\begin{equation}
 g=\widetilde g e^{-\psi L_3},\qquad
 \boldsymbol n=\widetilde g\boldsymbol e_1,\qquad
 \boldsymbol h=\widetilde g
       \begin{pmatrix}\cos\psi\\-\sin\psi\\0\end{pmatrix}.
 \label{eq:cyl-reconstruct}
\end{equation}
Since $L_1\boldsymbol e_1=0$, the sphere embedding is
\begin{equation}
 \boldsymbol n=
 \begin{pmatrix}
  \cosh( t_E)\\
  -i \sinh( t_E)\\
  0
 \end{pmatrix},
 \qquad
 \phi=-i  t_E,
 \label{eq:cyl-sphere}
\end{equation}
and the AdS embedding $\boldsymbol h$ is
\begin{equation}
 \boldsymbol h=
 \begin{pmatrix}
  \cos\psi\cosh( t_E)
      -i\sin\psi\sin\beta\sinh( t_E)\\
  -i\cos\psi\sinh( t_E)
      -\sin\psi\sin\beta\cosh( t_E)\\
  \sin\psi\cos\beta
 \end{pmatrix}.
\end{equation}
Define the radius of this end by
\begin{equation}
 \sinh\rho_a=\ell\sinh\theta_a.
 \label{eq:cyl-radius}
\end{equation}
Along the similar lines as in \ref{sec:sphere-boundary-terms}, one can derive that the global time $T$ is related to the worldsheet coordinate $t_E$ as 
\begin{equation}
    T= t_E-\delta_a,
\end{equation}
where
\begin{equation}
    \delta_a=\operatorname{arccosh}\!\left(\frac{k}{\cosh\rho_a}\right)
 =\operatorname{arctanh}\!\left(
       \frac{\sqrt{k^2-\cosh^2\rho_a}}{k}\right).
\end{equation}
Matching a single physical end to the standard dual giant gives
\begin{equation}
 J_a=N\sinh^2\rho_a=N\ell^2\sinh^2\theta_a.
 \label{eq:AdS-cyl-charge}
\end{equation}

\subsection*{On-shell action}

For the $v=0$ branch, the relevant part of the five-form is the AdS volume form, for which one has 
\begin{equation}
 \begin{aligned}
 C_4&=B_X\wedge \text{vol}_{S_X^2},\\
 B_X&=f(u)\widehat{\text{vol}}_{H_2} ,\qquad
 f(u)=\frac{\sinh4u}{8}-\frac u2.
 \end{aligned}
 \label{eq:C4}
\end{equation}
Using the relation $\iota^* \Sigma_3 = \text{vol}_{\C}$, the euclidean action for the anti-D3-brane can be written as
\begin{equation}
    S_{D3}^{E} = \frac{N}{2\pi^2} \int d^4\sigma (\sqrt{g}+P[C_4]) = \frac{2N}{\pi} \int_{\C} \iota^* \Phi_X,
\end{equation}
where
\begin{equation}
    \Phi_X \equiv \sinh^2u \Sigma_3 + B_X. 
\end{equation}
Now, substituting into this expression for $\Phi_X$ explicit expressions for $\Sigma_3$ and $B_X$ in terms of vielbein (which, in turn, can be represented through the Maurer-Cartan forms), one arrives at
\begin{equation}
 \Phi_X=-d V_X, \qquad V_X=\left(\frac{\sinh2u}{4}-\frac u2\right)\tau_1.
 \label{eq:primitive}
\end{equation}
Hence, on the BPS locus, the action can be written as
\begin{equation}
 \begin{aligned}
 S_{\mathrm{BPS}}
 =\frac{2N}{\pi}\int_{\C}\iota^*\Phi_X
 =-\frac{2N}{\pi}\oint_{\partial\C}
   \left(\frac{\sinh2u}{4}-\frac u2\right)\tau_1.
 \end{aligned}
 \label{eq:boundary-action}
\end{equation}
The one-form $\tau_1$ can be reconstructed from the group element \eqref{eq:cyl-gtilde}, which gives
\begin{equation}
 \begin{aligned}
 \tau_1={}
 \frac{\sinh\rho_a\cos(\chi)}
      {\sqrt{1+\sinh^2\rho_a\sin^2(\chi)}}\,d t_E
 -\frac{ k\cosh\rho_a\sinh\delta_a\,
                 \sinh\rho_a\sin(\chi)}
 {\sqrt{1+\sinh^2\rho_a\sin^2(\chi)}
      [k^2-1-\sinh^2\rho_a\sin^2(\chi)]}\,d\chi.
 \end{aligned}
 \label{eq:cyl-tau1-explicit}
\end{equation}
Then, each puncture gives to following contribution to the on-shell action:
\begin{equation}
 I_a=\frac{2N}{\pi}\int_0^\pi V_{X,\chi}\,d\chi.
 \label{eq:puncture-orientation}
\end{equation}
Plugging here the explicit form of the $V_{X,\chi}$, the integral reads
\begin{equation}
 \begin{aligned}
 \int_0^\pi V_{X,\chi}\,d\chi
 =-k\sqrt{k^2-\cosh^2\rho_a}\int_0^{\sinh\rho_a}
 \frac{R^2-\dfrac{R\operatorname{arcsinh}R}{\sqrt{1+R^2}}}
 {(k^2-1-R^2)\sqrt{\sinh^2\rho_a-R^2}}\,d R.
 \end{aligned}
 \label{eq:puncture-integral-R}
\end{equation}

\begin{equation}
    \frac{I_a}{N} = \arctanh \frac{\ell_0}{k} - \arctanh \frac{\ell_a}{k} - k\bigg( \sqrt{k^2-1}-\sqrt{k^2-1-\frac{J_a}{N}}  \bigg).
\end{equation}
In complete analogy with the sphere giant case, there is also an index contribution coming from the fact that the one-form $V_{X}$ is not globally well-defined:
\begin{equation}
    I_{ind} = 2N \big[ k\sqrt{k^2-1} - \arctanh \frac{\ell_0}{k}  \big].
\end{equation}
And the boundary term contribution is
\begin{equation}
 I_{\partial,a}^{\mathrm{finite}}=-J_a\delta_a.
 \label{eq:finite-charge-term}
\end{equation}
The total action is
\begin{equation}
    \frac{I_{\text{total}}}{N} = \arctanh \frac{\ell_0}{k} - \sum_{a=1}^3 \bigg(1 + \frac{J_a}{N}  \bigg) \arctanh \frac{\ell_a}{k} - k \sqrt{k^2-1} + \sum_{a=1}^3 k \sqrt{k^2-1-\frac{J_a}{N}}.
\end{equation}
Now, using
\begin{equation}
    \iota^* \Sigma_2 =0, \qquad \Sigma_2 = -d(i \sinh u \Tilde{\tau}_1)
\end{equation}
and plugging here explicit expression for $\Tilde{\tau}_1$ and integrating over the curve $\C$ (also accounting for the index contribution), one obtains that the following relation holds
\begin{equation}
    \sum_{a=1}^3 \sqrt{k^2-\cosh^2\rho_a} = \sqrt{k^2-1}.
\end{equation}
The total action then simplifies
\begin{equation}
    \frac{I_{\text{total}}}{N} = \arctanh \frac{\ell_0}{k} - \sum_{a=1}^3 \bigg( 1+\frac{J_a}{N} \bigg) \arctanh \frac{\ell_a}{k},
\end{equation}
which again agrees with the gauge theory large-$N$ asymptotics.

\end{appendices}

\bibliographystyle{JHEP}
\bibliography{GG3pt}

\end{document}